\documentclass[
english,aps,prb,amsmath,amssymb,twocolumn,letterpaper,citeautoscript,superscriptaddress,longbibliography
]{revtex4-2}
\usepackage{multirow}
\usepackage{multirow}
\usepackage{svg}
\usepackage{graphicx}
\usepackage{dcolumn}
\usepackage{bm}

\usepackage{tikz}
\usepackage{hyperref}

\hypersetup{linkcolor=blue,urlcolor=blue,colorlinks,citecolor=blue}
\usepackage{subfiles}
\usepackage{makecell}

\newcommand{\prlsection}[1]{{\it {#1}---}}

\begin{document}

\preprint{APS/123-QED}

\title{
Probing chiral Majorana edge modes with a quantum impurity}

\author{Syeda Neha Zaidi}

\affiliation{Department of Physics and Astronomy, Purdue University, West Lafayette, Indiana 47907 USA}

\author{Jukka I. V\"ayrynen}

\affiliation{Department of Physics and Astronomy, Purdue University, West Lafayette, Indiana 47907 USA}

\date{\today}

\begin{abstract}
Electrically neutral chiral edge modes, such as Majorana modes, have been predicted in a variety of topological materials, including $p_x + ip_y$ superconductors, fractional quantum Hall systems, and quantum anomalous Hall systems, but unambiguous experimental evidence remains elusive. Since Majorana modes carry no charge, their detection is difficult. 

No single probe is likely to be sufficient to identify these modes conclusively, and independent probes are needed. 
Here we propose a scheme that is sensitive to the total number of Majoranas, irrespective of their chirality. 
The edge, hosting $M^\prime=M^\prime_L+M^\prime_R$ Majorana modes, where $M^\prime_{L}$ ($M^\prime_{R}$) is the number of left- (right) movers, is coupled to a topological impurity of $M$ Majoranas through an SO($M$) topological Kondo-like interaction, and we calculate the impurity entropy as a function of the coupling strength. Varying the coupling changes the impurity entropy in characteristic ways that depend on $M$ and $M^\prime$. At strong coupling, when the edge hosts at least as many Majoranas as the impurity ($M' \geq M$), the entropy vanishes for even $M$, signalling complete screening, while for odd $M$ a residual entropy of $\tfrac{1}{2}\ln 2$ remains. When the impurity hosts more Majoranas than the edge ($M>M'$), a residual entropy always survives at strong coupling. These signatures provide a reference against which experiments can be compared, giving an indirect thermodynamic signature of the edge modes. This is a different probe compared to, for instance, the thermal Hall probe, which relies on the chiral central charge $(M_L^\prime-M_R^\prime)/2$.
\end{abstract}
\maketitle

\prlsection{Introduction and setup} 
Majorana fermions are charge-neutral quasiparticles that can emerge in topological superconductors, quantum Hall states, and Kitaev quantum spin liquids. \cite{Kitaev_2001, Ivanov_2001, Read_2000, Matsuda_2025}. Localized Majorana modes are candidate building blocks for fault-tolerant quantum computation, while chiral Majorana edge modes offer a boundary signature of the bulk topological phase \cite{PhysRevLett.114.236803,10.1038/ncomms12297}, as expected in $p+ip $ superconductors and in non-Abelian quantum Hall states. Their absence where chiral order is anticipated is also informative, since it may point to a different pairing symmetry \cite{PhysRevLett.115.087003} or a topologically trivial phase rather than the expected one.

Detecting these modes is difficult. Being electrically neutral, they are invisible to traditional charge transport experiments. Therefore, experiments will either have to rely on interferometry-based techniques \cite{Klocke_2021}, developing special circuits that make indirect electrical measurements \cite{Aasen_2020}, or, as is more common, rely on thermal transport, like the thermal Hall conductance~\cite{Banerjee2018, Kasahara2018}. Signals from other heat carriers like phonons and magnons~\cite{PhysRevX.12.021025, Czajka2023} have kept such measurements from being conclusive. 
Additionally, the chiral central charge probed by thermal Hall conductance is not sensitive to counter-propagating pairs of Majoranas. 
Since no single probe is likely to settle the question, independent measurements that converge on the same conclusion are valuable. We propose an indirect thermal probe of chiral Majorana edge modes that relies on the entropic profile of a quantum impurity coupled to the edge modes. 

The impurity we consider is a topological superconducting island, hosting $M$ localized Majorana modes and a charging energy $E_c$. These Majoranas are in a  ground state manifold, separated from the excited states by an energy gap $\Delta_\mathrm{topo}$. 

\begin{figure}[t]
    \centering
    \includegraphics[width=0.8\linewidth]{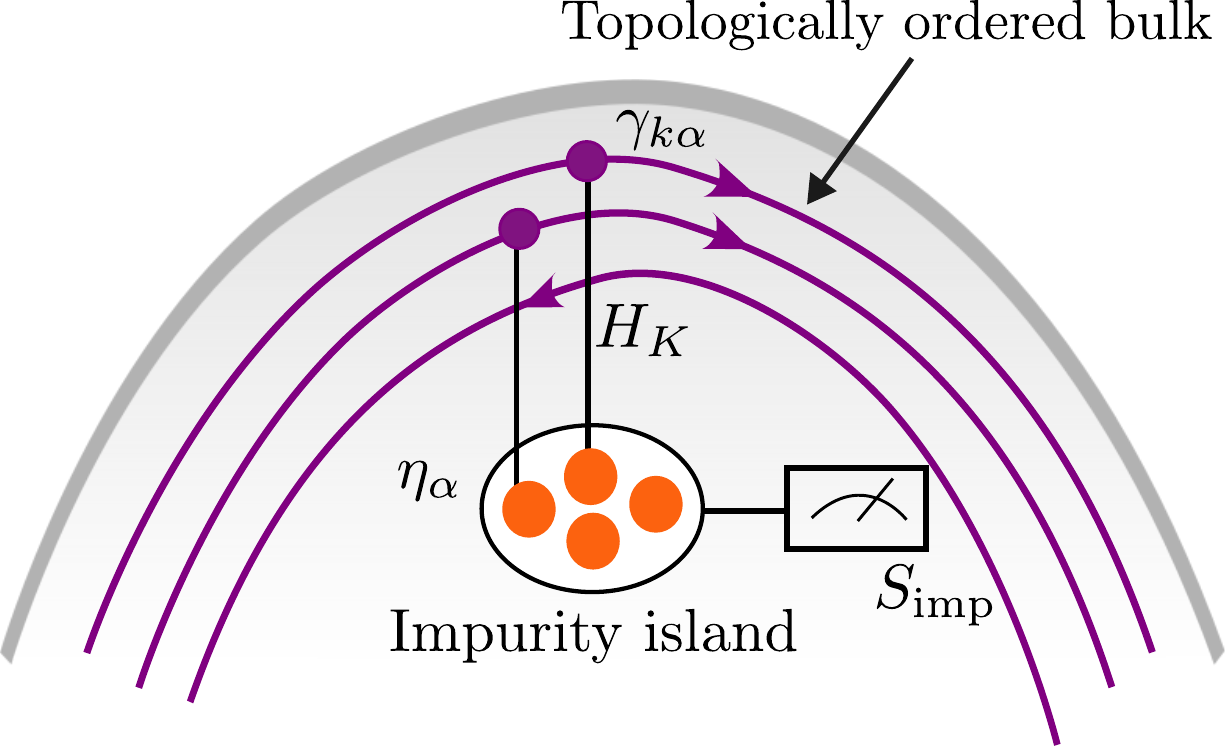}
    \caption{Setup: The edge of a topological bulk supporting $M^\prime$ chiral Majorana modes ($\gamma_{k\alpha}$) is coupled to a topological impurity hosting $M$ Majorana modes ($\eta_\alpha$) at $x=0$, via a Kondo-like coupling $H_K\propto J_K$ [see Eq.~(\ref{eq:H-Kondo})], where $k$ labels the momentum and $\alpha$ labels the SO($M$) flavor. The impurity island may either be inside or outside the bulk, as long as it is strongly coupled to the edge. The impurity entropy $S_\mathrm{imp}$ as a function of temperature over $J_K$ experiences a crossover, which we use as a diagnostic for the presence of Majorana modes at the edge.
    }
    \label{fig:setup}
\end{figure}

In the low-temperature regime $T\ll E_c, \Delta_\mathrm{topo}$, the charge parity of the island is fixed by the charging energy and the system is confined to its $2^{M/2-1}$-dimensional (for $M$ even) ground state manifold~\cite{PhysRevLett.109.156803}. 
Real charge transfer between the island and the edge is then suppressed. Virtual tunneling at the contact $x=0$ (Fig.~\ref{fig:setup}) generates a parity-conserving exchange between island and edge Majorana bilinears.

We focus on isotropic exchange familiar from the topological Kondo effect~\cite{PhysRevLett.109.156803, PhysRevLett.113.076401, B_ri_2013}, which describes the behavior of a broad class of anisotropic tunneling contacts at temperatures below the Kondo temperature, $T \ll T_K$. In particular, for $M=M^\prime=4$, the screened fixed point is stable against weak  exchange anisotropy of the most general form~\cite{SuppMat}.

The impurity and edge SO($M$) generators  are realized as bilinears of the impurity Majorana zero modes $S_d^{A=(\alpha,\beta)}=i\hat\eta_\alpha\hat\eta_\beta$ and the edge Majorana fields $S_c^{A=(\alpha,\beta)}=i\hat\gamma_\alpha(0)\hat\gamma_\beta(0)$, where $\hat\gamma_\alpha(0)$ is the itinerant mode at $x=0$ on the edge. There are $M(M-1)/2$ such $(\alpha,\beta)$ pairs, corresponding to $\alpha<\beta$ for $\alpha,\beta=1,\dots,M$, which label the SO($M$) flavors. The total Hamiltonian then reads $\hat H=\hat H_0 + \hat H_K$, where
\begin{align}
    \hat H_0 =& \frac12\sum_{k=-\Lambda}^\Lambda\sum_{\alpha=1}^{M} \epsilon_{k\alpha} \hat\gamma_{k\alpha}^\dagger \hat\gamma_{k\alpha}, \\\hat H_K=&\frac{J_K}{M}\sum_{\alpha<\beta}\hat\eta_\alpha\hat\eta_\beta \hat \gamma_{\beta}(0)\hat\gamma_{\alpha}(0),\label{eq:H-Kondo}
\end{align}
assuming $M=M^\prime$, where $M^\prime$ is the number of edge modes. In the Supplemental Material~\cite{SuppMat}, we derive Eq.~(\ref{eq:H-Kondo}) for equal tunneling strengths between paired modes and show that the screened fixed point is stable to weak exchange anisotropy for $M=M^\prime=4$.  Here, $\epsilon_{k\alpha}=\sigma_\alpha\hbar vk$, is the low-energy dispersion (below the momentum cutoff $\Lambda$) of the edge modes, which may have either chirality allowed by $\sigma_\alpha=\pm 1$. Hence, this model depends on the total number of edge modes $M'$ instead of the chiral central charge $\sum_{\alpha} \sigma_{\alpha}/2$.  We also emphasize that the edge modes need not couple with the impurity Majoranas all at the same position: if each edge mode couples to a distinct impurity Majorana at a different position, we can shift the coordinates of each coupling to $x=0$, assuming the edge is translationally invariant~\cite{SuppMat}.

In addition to $\hat H_K$, the impurity may host terms of the form $i\epsilon_Z\hat\eta_\alpha\hat\eta_\beta$ ($\alpha\neq\beta$). Such terms may arise either from a finite overlap between Majorana zero modes or from a single edge mode coupling to two impurity modes. While the former contribution can be exponentially suppressed by sufficiently separating the impurity Majoranas, the latter might not. These terms act as effective Zeeman fields on the impurity~\cite{Altland_2014, PhysRevLett.113.076401}. We postpone the discussion of these terms to a later section of the paper and to the Supplemental Material~\cite{SuppMat}.

The Hamiltonian $\hat H$ realizes the topological Kondo effect with a \textit{single} SO($M$) Majorana channel and is therefore exactly screened~\cite{Tsvelik_2014,SciPostPhys.20.2.032, Altland_2014} for even $M$, unlike the originally proposed complex realization of the model~\cite{PhysRevLett.109.156803, PhysRevLett.113.076401, B_ri_2013}. This leads to the main entropic signature presented next.  

\prlsection{Impurity entropy}
We use the thermodynamic ``impurity entropy'' $S_\mathrm{imp}$ \cite{affleck2009quantumimpurityproblemscondensed,doi:10.7566/JPSJ.90.024708} 
\begin{equation}
    S_\mathrm{imp}(T)=S(T)-S_\mathrm{bath}(T), \label{eq:Simpdef}
\end{equation}
 which is an experimentally accessible property of the quantum impurity~\cite{PhysRevLett.128.146803, PhysRevLett.123.147702, hartman2018direct, child2021entropy, piquard2026experimentalevidencefractionalentropy, drayne2026entropicsignaturessingleimpuritykondo}. 
 The impurity entropy is influenced by the coupling to the edge Majorana modes and thus serves as a probe to detect the edge modes. For $T\gg T_K$, the impurity entropy is the entropy of an isolated system with $M/2$ zero-energy complex fermions projected to a fixed total parity, $k_B \left(N - 1\right) \ln 2$, for even $M=2N$. For odd $M=2N+1$, the inclusion of an additional spectator Majorana yields a fixed-parity entropy of $Nk_B\ln 2$.

The strong coupling limit $T\ll T_K$ was previously studied in the context of boundary conformal field theory (BCFT)~\cite{doi:10.7566/JPSJ.90.024708} in the case $M^\prime=M$. It was found that $S_\mathrm{imp}(T\ll T_K)\to0$ when $M=2N$, corresponding to exact screening of the impurity. When $M=2N+1$, $S_\mathrm{imp}(T\ll T_K)\to k_B \tfrac12 \ln 2$, reflecting the quantum dimension of 2 associated with the spinor representation. Thus, the impurity entropy as a function of the exchange strength serves as a probe of the edge Majoranas modes. 
However, BCFT does not provide a crossover function that tracks how impurity entropy changes between the two limits. Therefore, we resort to an approximate calculation for large-$M$.
 In what follows, we develop a mean-field framework in the large-$M$ limit, considering cases with generic $M$ and $M^\prime$, and obtain an approximate crossover function that tracks the impurity entropy from weak coupling to strong coupling.

\prlsection{Large-$M$ saddle-point approximation}
We now analyze the interacting system in the large-$M$ limit and extract its thermodynamic properties from the partition function using a saddle-point approximation. The benefit of this approximation is that we can obtain explicit cross over functions while, as we will see, retaining the qualitative behavior expected from boundary conformal field theory~\cite{doi:10.7566/JPSJ.90.024708}. 

The partition function as a path integral over Grassmann fields is \cite{shankar2017quantum} ($\hbar=k_B=1$),
\begin{equation}
    \mathcal Z =\mathcal Z_0 \int \mathcal{D}(\gamma,\eta) \exp{\left[-\int_0^\beta \mathcal L(\gamma,\eta;\tau) d\tau\right]},\label{eq:partition-function-01}
\end{equation}
where $\beta = 1/T$ is the inverse temperature and 
\begin{equation}
     \mathcal L(\gamma,\eta;\tau)=\frac12\sum_{k=-\Lambda}^\Lambda\sum_{\alpha=1}^{M} \gamma_{-k\alpha}\partial_\tau\gamma_{k\alpha} + \frac14\sum_{\alpha=1}^M\eta_\alpha\partial_\tau\eta_\alpha+H(\gamma,\eta),\label{eq:lagrangian}
\end{equation} the Lagrangian. Here, $\gamma_{k\alpha}$ and $\eta_{\alpha}$ are the Grassmann fields associated with the Majorana operators $\hat{\gamma}_{k\alpha}$ and $\hat{\eta}_{\alpha}$, respectively, and  $H(\gamma,\eta)$ is obtained from $\hat H=\hat H_0+\hat H_K$ by replacing the Majorana operators with their Grassmann counterparts. 

The prefactor $\mathcal{Z}_0$ is a partition function over auxiliary fields introduced to create coherent states corresponding the Majorana operators \cite{shankar2017quantum}. These auxiliary fields do not couple with the fields $\gamma_{k\alpha}$ and $\eta_{\alpha}$, making $\mathcal Z_0$ independent of the parameters of the physical Hamiltonian. It, therefore, only contributes a multiplicative constant to $\mathcal Z$, which we absorb into the overall normalization of the path integral.

To progress with Eq.~(\ref{eq:partition-function-01}), we must handle the interaction term, which is quartic in Grassmann fields, and so cannot be integrated over directly. It can be decoupled via a Hubbard-Stratonovich transformation \cite{coleman2015introduction}, at the cost of introducing an auxiliary bosonic field $\Delta(\tau)$. The Kondo interaction term can be written as $\hat H_K =-\tfrac{J_K}{2M}\left[i\sum_{\alpha=1}^M \hat\gamma_\alpha(0)\hat\eta_\alpha\right]^2+\mathrm{const.}$ Then,
\begin{equation}
    e^{-\int_0^\beta d\tau H_K}=\int\mathcal{D}(\Delta) e^{-\int_0^\beta d\tau\left[i\Delta \sum_{\alpha=1}^M \hat\gamma_\alpha(0)\hat\eta_\alpha+\frac{M\Delta^2}{2J_K}\right]}
\end{equation}

and the Hamiltonian in Eq.~(\ref{eq:lagrangian}) is thereby modified according to $\hat H(\hat\gamma,\hat\eta)\to \hat H(\hat\gamma,\hat\eta,\Delta)$, where $\hat H(\hat\gamma,\hat\eta,\Delta)=\hat H_0 + {i\Delta}\sum_{\alpha=1}^M\hat\gamma_\alpha(0)\hat\eta_\alpha + \frac{M\Delta^2}{2J_K}$.

The effect of this decoupling has been to give a Lagrangian quadratic in fermionic fields, so we can integrate them out. Since all fermions have $M$ flavors, this yields an effective action for $\Delta$ that has $M$ as a prefactor. Then, in the limit of large-$M$, the path integral is dominated by the flavor symmetric saddle-point $\bar\Delta$, which we further assume to be static. The saddle-point treatment maps the topological Kondo problem to a mean-field resonant-level model where the Majorana edge fermions $\hat\gamma_{k\alpha}$ hybridize with the impurity Majorana modes $\hat\eta_\alpha$. The hybridization width $\Gamma = 2\bar{\Delta}^2/ v$ is fixed by the consistency condition $\bar{\Delta} = -iJ_K\langle \hat\gamma_\alpha(0)\hat\eta_\alpha \rangle$. Solving it
gives $ \Gamma \approx D\,e^
{-\frac{1}{4\nu J_K}}$ \cite{SuppMat},
where $D$ is the bandwidth of the impurity Majoranas in the low-energy limit associated with the momentum cutoff $\Lambda$ and $\nu=1/(2\pi v)$ is the energy-independent density of states.

Furthermore, since $\Gamma$ is the only dynamically generated energy scale in this treatment, we expect $\Gamma\sim T_K$, where $T_K$ is the Kondo temperature. Indeed, Kondo temperature obtained via RG methods in \cite{PhysRevLett.109.156803, PhysRevLett.110.216803, PhysRevLett.110.196401, PhysRevLett.113.076401, PhysRevB.89.045143, Altland_2014, Herviou:2016vsp, PhysRevB.96.205403} verify this intuition.

Note that in the mean-field treatment, we work in an enlarged Hilbert space without imposing the island parity constraint. This allows for a nonzero expectation value of the hybridization operator $i\sum_{\alpha=1}^M\hat\gamma_\alpha(0)\hat\eta_\alpha$, which is odd under island parity~\footnote{Parity conservation is restored by fluctuations in the sign of $\bar\Delta(\tau)$ at finite $M$, see Ref.~\cite{Coleman_1995}.}. Since fixing the total parity removes only one degree of freedom, its contribution to the entropy is subleading in the large-$M$ limit. Accordingly, the saddle-point approximation captures the leading extensive contribution to the entropy crossover, while the fixed-point entropies follow independently from the BCFT analysis above.

\prlsection{Saddle-point impurity entropy} We now explicitly evaluate $\mathcal Z$ under the saddle-point approximation to obtain the low-temperature thermodynamic entropy and from it the impurity entropy, Eq.~(\ref{eq:Simpdef}). Let us assume first that there are an even number of Majorana modes at the edge and the impurity site each, i.e., $M^\prime=M=2N$. This corresponds to $N$ complex fermion modes in each subsystem. Then, the Lagrangian can be written as $\mathcal L=\psi_{in}^\dagger (-i\omega_n+\underbar{h})\psi_{in}\equiv \mathcal L_{2N}$, where $\hat\psi_{in}=[(\hat c_{in}), \hat f_{in}]^\mathrm T$ is a spinor of complex fermions $(\hat c_{i})=(\hat c_{k_1i}, \hat c_{k_2i}, \dots)$ and $\hat f_i$  obtained by combining pairs of Majorana operators, $\omega_n =\pi T(2n+1)$ are the fermionic Matsubara frequencies, and 
\begin{equation}
    \underbar{h}=\left(\begin{array}{c|c}
\begin{array}{ccc}
\epsilon_{k_{1}}\\
 & \epsilon_{k_{2}}\\
 &  & \ddots
\end{array} & \begin{array}{c}
\frac{2\bar{\Delta}}{\sqrt{L}}\end{array}\\
\hline \begin{array}{c}
\frac{2\bar{\Delta}}{\sqrt{L}}\end{array} & 0
\end{array}\right)\label{eq:h}
\end{equation}
Obtaining the partition function is now straightforward. By standard Gaussian integration, we find~\cite{SuppMat}

  $
  \mathcal Z\equiv\mathcal Z_{2N}=\prod_{n=-\infty}^\infty\prod_{i=1}^N\mathrm {det}\left[-i\omega_n+\underbar h\right].
  $

Various thermodynamic properties can be extracted from this partition function. We focus our attention on the thermodynamic entropy $S=\partial_T(T\ln\mathcal Z)$ of the system, from which we will construct a probe for itinerant Majorana edge modes. We find that the total entropy  takes the form $S(\Gamma/T)=S_\mathrm{bath}(T)+NS_\mathrm{hyb}(\Gamma/T)$.
Here $S_\mathrm{bath}(T)=N\sum_{k=-\infty}^\infty\ln\left(1+e^{-\beta\epsilon_k}\right)$ \cite{bruus_manybody_2004,coleman2015introduction,altland2023condensed} is the entropy of the conduction Majorana bath, and
\begin{align}
    S_\mathrm{hyb}\left(\frac\Gamma T\right)=\int_{-\infty}^\infty\frac{dx}{\pi}s(x)\frac{(\Gamma/T)}{x^2+(\Gamma/T)^2}
    \label{eq:S-hyb}
\end{align}
is the hybridization entropy of each Majorana mode coupled to the bath. 
Here  $s(x)=-f(x)\ln f(x)-[1-f(x)]\ln [1-f(x)]$ is the single-particle entropy function with $f(x)$  the Fermi distribution.  
Hybridization broadens the sharp impurity level into a Lorentzian resonance between the impurity and the edge \cite{sachdev2023quantum}, visible in Eq.~(\ref{eq:S-hyb}). 

\begin{figure}[t]
    \centering
    \includegraphics[width=\linewidth]{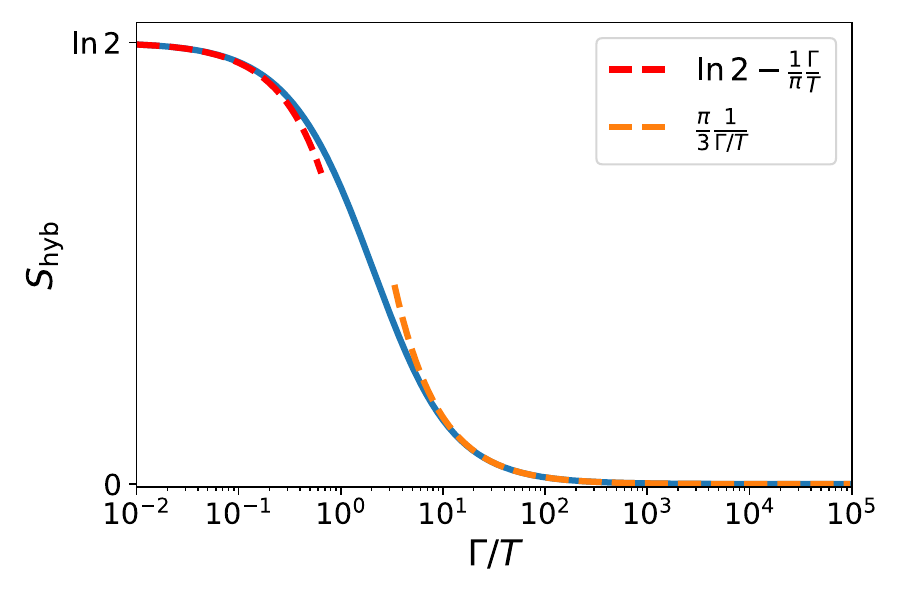}
    \caption{Hybridization entropy $S_\mathrm{hyb}$ as a function of $\Gamma/T$, where $\Gamma=2\bar\Delta^2/\ v$ is the width of the resonant level signifying the hybridization of the conduction Majorana modes with the impurity Majorana modes. }
    \label{fig:Shyb}
\end{figure}

Varying $\Gamma/T$ gives the following limiting behavior: for $T\gg\Gamma$ (edge and impurity decoupled) $S_\mathrm{hyb}(\Gamma/T)\to\ln2-\tfrac1\pi\tfrac\Gamma T$; for $T\ll\Gamma$ (impurity hybridized by the edge), $S_\mathrm{hyb}(\Gamma/T)\to\tfrac1{\Gamma/T}\tfrac\pi3$ \cite{SuppMat}. These behaviors are illustrated in Fig.~\ref{fig:Shyb}.

The above hybridization entropy fully  determines the impurity entropy, Eq.~(\ref{eq:Simpdef}). For the $M^\prime=M=2N$ case being discussed, $S_\mathrm{imp}(\Gamma/T)=NS_\mathrm{hyb}(\Gamma/T)$, so 
the impurity entropy changes from $N \ln 2$ at weak coupling to 0 at strong coupling. 

The former entropy corresponds to the entropy of $N$ complex fermion modes present at the impurity; at strong coupling, the edge modes hybridize strongly with the impurity Majoranas and the entropy vanishes. 
This result corresponds to an exact screening of the impurity {predicted by boundary conformal field theory}~\cite{SciPostPhys.20.2.032,doi:10.7566/JPSJ.90.024708}. 

More generally, we find the the impurity entropy takes the form:
\begin{equation}
    S_\mathrm{imp}\left(\frac\Gamma T\right)=c_{M,M^\prime}\ln2+d_{M,M^\prime}S_\mathrm{hyb}\left(\frac\Gamma T\right). \label{eq:SimpGeneral}
\end{equation}
Here, $c_{M,M^\prime}$ is the number of unhybridized Majoranas at strong coupling, and $d_{M,M^\prime}$ is the number of impurity–edge mode pairs that hybridize, setting the weight of the universal crossover function $S_\mathrm{hyb}$. In the case of $M^\prime=M=2N$, we have found $c_{M,M^\prime}=0$ and $d_{M,M^\prime}=N$, indicating that all modes at the impurity have hybridized with the edge. 
The remainder of this section is devoted to determining  $c_{M,M^\prime}$ and $d_{M,M^\prime}$ for each class of $(M,M^\prime)$, culminating in the closed-form expressions for arbitrary $M,M^\prime$.

An odd number of impurity Majorana modes $M=2N+1$ coupled to as many edge modes is handled similarly. In fact, the Lagrangian splits as $\mathcal L\equiv \mathcal L_{2N+1}=\mathcal L_{2N}+\mathcal L_1$, with 
\begin{equation}
    \mathcal{L}_1=\frac12\sum_{k=-\infty}^\infty\gamma_{-k}(\partial_\tau+\epsilon_k)\gamma_{k} + \frac14\eta\partial_\tau \eta + i\bar\Delta\gamma(0)\eta
\end{equation} 
being the Lagrangian for one edge mode and impurity mode. Since Grassmann bilinears commute, the partition function is $\mathcal Z\equiv \mathcal Z_{2N+1}=\mathcal Z_{2N}\mathcal Z_1$, where $\mathcal Z_1$ is the partition function corresponding $\mathcal L_1$. We find $c_{M,M^\prime}=\frac12\ln 2$ and $d_{M,M^\prime}=N+\tfrac12$ \cite{SuppMat}, so that  $\lim_{\Gamma/T\to 0}S_\mathrm{imp}(\Gamma/T)\to (N+1)\ln 2$ as  and $\lim_{\Gamma/T\to \infty}S_\mathrm{hyb}(\Gamma/T)\to \tfrac12\ln 2$. The $\Gamma/T\to 0$ value is the entropy of $N+1$ complex fermion modes: since the impurity island must contain an even number $2N+2$ of Majorana modes~\cite{Note1}, even if only $2N+1$ are coupled to the edge Majoranas. As the  coupling grows, all but one of these modes pair with the edge and are screened. 
This unpaired Majorana mode is associated with the impurity entropy $S_\mathrm{imp}=\tfrac12\ln2$ \cite{PhysRevB.46.10812, Fendley_2009, Rozhkov1998}. These $c_{M,M^\prime}$ values agree with the result obtained through boundary conformal field theory.

 The discussion so far assumed $M^\prime=M$, but this not required. In fact, the results hold for any $M^\prime\geq M$, since the extra modes do not couple with the impurity. 
In this case, our method does not detect all of the edge modes. 

When $M^\prime < M$, the impurity remains underscreened but its entropy change is still sensitive to the number of edge Majoranas. 
 For the saddle-point approximation to remain applicable in this case, we assume that $M^\prime$ is large. 
 Then, the discussion had above follows similarly, with the difference that there remain $M-M^\prime$, uncoupled Majorana modes at the impurity in the limit of strong coupling, contributing to the impurity entropy. The Lagrangian splits as $\mathcal L=\mathcal L_{M^\prime}+\mathcal{L}^0_{M-M^\prime}$: the entropy due to the $\mathcal L_{M^\prime}$ piece is identical to the entropy obtained in the $M\leq M^\prime$ cases; the term $\mathcal L_{M-M^\prime}^0=\int_0^\beta d\tau \sum_{\alpha=1}^{M-M^\prime} \eta_\alpha\partial_\tau\eta_\alpha$ is due to the uncoupled modes and always contributes a fixed entropy. For instance, when $M^\prime=2N^\prime$ and $M=2N+1$, we find $c_{M,M^\prime}=(N-N^\prime+\tfrac12)$ and $d_{M,M^\prime}=N^\prime$ \cite{SuppMat}, meaning that of the $\tfrac{2N+1}2\ln2$ total entropy of the impurity modes, $N\ln2$ is removed due to hybridization with the edge. Refer to Tab.~\ref{tab:c-d-cases} for a summary of all ($M$, $M^\prime$) cases. 
 Based on these results, we find the general expressions for $c_{M,M^\prime}$ and $d_{M,M^\prime}$
\begin{align}
    c_{M,M^\prime} =& \left\lceil\frac M2 \right\rceil -\frac{\mathrm{min}(M,M^\prime)}2,\\d_{M,M^\prime}=&\frac{\mathrm{min}(M,M^\prime)}2,
\end{align}
where $\lceil\dots\rceil$ denotes the ceiling function, which rounds its argument up to the nearest integer.

\prlsection{The effect of Zeeman terms} 
We briefly mention the effect of including Zeeman-like terms $H_z=i\sum_{i<j}h_{ij}\hat\eta_i\hat\eta_j$ in the Hamiltonian, where $h_{ij}=-h_{ji}$ are the non-local couplings corresponding to overlaps between Majorana bound states \cite{Altland_2014}. (The overlap may arise from coupling to the edge modes~\cite{SuppMat}.) 
We find that the hybridization part of the impurity entropy, Eq.~(\ref{eq:SimpGeneral}),  $d_{M,M^\prime}S_\mathrm{hyb}(\Gamma/T)$ modifies to 
\begin{equation}
    (d_{M,M^\prime}-1)S_\mathrm{hyb}\left(\frac\Gamma T\right) + S_{z,\mathrm{hyb}}\left(\frac{\epsilon_z}{T},\frac{\Gamma}{T}\right),
\end{equation} 
where
\begin{equation}
  S_{z,\mathrm{hyb}}\!\left(\frac{\epsilon_z}{T},\frac{\Gamma}{T}\right)
  = \int_{-\infty}^{\infty}\frac{dx}{\pi}\,
    s(x)\,\frac{\Gamma/T}{(x-\epsilon_z/T)^2+(\Gamma/T)^2}
  \label{eq:S_zhyb}
\end{equation}
is the hybridization entropy of the Zeeman-coupled Majorana modes \cite{SuppMat}. Here
$s(x)$ is the single-particle fermionic entropy, see Eq.~(\ref{eq:S-hyb}). 
For large Zeeman field, $\epsilon_z /T \gg 1$, the $S_{z,\mathrm{hyb}}$ vanishes as the pair of Majoranas is frozen out and does not contribute to the entropy~\cite{SuppMat}.

\begin{table}
\centering 
\renewcommand{\arraystretch}{1.5} 
\begin{tabular}{|c|c|c|c|c|}
\hline
 & $M$ & $M^\prime$ & $c_{M,M'}$ & $d_{M,M'}$ \\
\hline
\multirow{2}*{$M \le M'$} & \(2N\)   & \multirow{2}*{any} & 0 & \(N\) \\
\cline{2-2} \cline{4-5}
                          & \(2N+1\) &                                & \(\tfrac{1}{2}\) & \(N+\frac12\) \\
\hline \hline
\multirow{4}*{$M > M'$}   & \multirow{2}*{\(2N\)}   & \(2N'\)     & $N-N^\prime$   & $N^\prime$   \\
\cline{3-5}
                          &                         & \(2N'+1\)   & $N-N^\prime-\tfrac12$   & $N^\prime+\frac12$   \\
\cline{2-5}
                          & \multirow{2}*{\(2N+1\)} & \(2N'\)     & $N-N^\prime+1$   & $N^\prime$   \\
\cline{3-5}
                          &                         & \(2N'+1\)   & $N-N^\prime+\frac12$   & $N^\prime+\frac12$   \\
\hline
\end{tabular}
\caption{The number of unhybridized Majoranas $c_{M,M^\prime}$ at strong coupling, and the number of impurity--edge mode pairs $d_{M,M^\prime}$ that hybridize for all combinations of the impurity mode count $M$ and edge mode count $M^\prime$. The parity of the Majorana modes at the edge is inconsequential when $M\leq M^\prime$, since the entropy due to $M^\prime-M$ modes in excess of $M$ is neglected in the definition of the impurity entropy $S_\mathrm{imp}$. This table can be used to readily obtain the impurity entropy, Eq.~(\ref{eq:SimpGeneral}), in limiting cases: at zero coupling, the impurity entropy is $S_\mathrm{imp}=(c_{M,M^\prime}+d_{M,M^\prime})\ln2$; at strong coupling, the impurity entropy is $S_\mathrm{imp}=c_{M,M^\prime}\ln2$.   }
\label{tab:c-d-cases}                  
\end{table}

\prlsection{Conclusion}
We have proposed an experimental scheme for detecting chiral Majorana edge modes in topological materials. The scheme couples the edge to a topological superconducting island hosting Majorana zero modes, and uses the impurity entropy as an indirect probe of the edge. As the edge-impurity coupling strength is varied, the impurity entropy changes in characteristic ways that depend on the number of Majoranas on the edge and the impurity, so these entropy signatures can serve as a reference for experiments. 
Recent progress in fabricating devices that host topological superconducting phases, notably by Microsoft \cite{aghaee2025distinctlifetimesxz}, and advancement in entropy measurement protocols in mesoscopic devices~\cite{PhysRevLett.128.146803, PhysRevLett.123.147702, hartman2018direct, child2021entropy, piquard2026experimentalevidencefractionalentropy, drayne2026entropicsignaturessingleimpuritykondo} suggest that our  protocol is within reach of current experimental capabilities. 
The proposed method relies on the similar symmetries of the edge modes and the impurity, allowing the former to screen the impurity degrees of freedom. 
Our proposal is agnostic to the chirality of the edge modes and can be complemented by established thermal transport signatures \cite{Banerjee2018,Kasahara2018}. 
The mean-field approach may also be used to study the Kondo lattice problem~\cite{Doniach1977,Coleman_1995,lavagna1999kondolatticemodel, Janssen_2022} of SO$(M)$ impurities. 

\prlsection{Acknowledgements}
This work was supported by the National Science Foundation award number DMR-2540313. J.I.V. thanks OpenAI's ChatGPT for Academic Researchers program. 

\prlsection{AI Use Disclosure} 
OpenAI GPT-6.3 was used to perform the calculation and write Sec. 1 of the Supplemental Material~\cite{SuppMat}, as well as to review the manuscript for clarity, consistency, and technical accuracy. 
Claude Sonnet 5.6 was used to assist with the calculation presented in Sec. 6.C of the Supplemental Material. Claude was provided with a similar calculation previously performed by S.N.Z. and instructed to extend it to the case considered in Sec.~6.C. 
The AI-generated content was subsequently reviewed and verified by the authors.
\bibliography{bib}

\begin{widetext}
\newpage

\begin{center}
    Supplementary materials on \\
\textbf{``Probing chiral Majorana edge state with quantum impurity''}\\
Syeda Neha Zaidi$^{1}$, Jukka I. V{\"a}yrynen$^{1}$, \\ 
$^{1}$ \textit{Department of Physics and Astronomy, Purdue University, West Lafayette, Indiana 47907, USA}
\end{center}

In this supplementary material, we derive the results presented and discussed in the main text. In Sec.~\ref{supp:tunneling}, we derive the Kondo exchange Hamiltonian stated in Eq.~(\ref{eq:H-Kondo}). In Sec.~\ref{supp:kondo-temp}, we obtain the Kondo temperature by solving the consistency equation at the large-$M$ saddle point. In Sec.~\ref{supp: impurity-entropy}, we calculate the impurity entropy for all generic $M$ and $M^\prime$ values. In Sec.~\ref{supp:Shyb-asymptotes}, we study the asymptotic behavior of the entropy crossover function $S_\mathrm{hyb}$. Finally, in Sec.~\ref{supp:Zeeman}, we derive how this crossover function modifies upon the introduction of a Zeeman-like coupling between two impurity Majorana modes.

\section{From electron tunneling to Majorana exchange}
\label{supp:tunneling}

In this section, we derive the exchange Hamiltonian
in Eq.~(\ref{eq:H-Kondo}) from microscopic electron
tunneling and discuss the conditions under which
the isotropic model describes the low-energy physics.
We then examine the stability of this model against
exchange anisotropy, with particular attention to the
experimentally relevant case of a four-Majorana island.

\subsection{Microscopic tunneling and exchange}

We consider a  Coulomb-blockaded topological superconducting island  with charging Hamiltonian 
$\hat H_C=E_c(\hat N-n_g)^2$, where $\hat N$ counts
electrons and $n_g$ is the gate-induced charge in units
of the electron charge. Let $N_0$ minimize the charging
energy and let $E_\pm=E_c[1\pm 2(N_0-n_g)]$ denote
the energies required to add or remove an electron.

We first consider a point contact between the island
and the edge at $x=0$. Projecting the electron tunneling
Hamiltonian onto the subgap modes gives
\begin{equation}
 \hat H_t=e^{i\hat\varphi/2}\hat A+\mathrm{H.c.},
 \qquad
 \hat A=\sum_{\alpha=1}^{M}\sum_{a=1}^{M^\prime}
 t_{\alpha a}\hat\eta_\alpha\hat\gamma_a(0),
 \label{eq:microscopic_tunneling}
\end{equation}
where $e^{i\hat\varphi/2}$ raises the island charge by one electron and $\hat\eta_\alpha$ changes the parity of the island Majoranas. The complex tunneling amplitudes $t_{\alpha a}$ describe the coupling between the $M$ island Majoranas and the $M^\prime$ edge modes.

At energies well below $E_\pm$ and the bulk gaps,  charge fluctuations are suppressed. Virtual transitions through the charge states $N_0\pm1$ generate an effective interaction within the charge-$N_0$ sector. 
To second order in tunneling, we obtain~\cite{PhysRevLett.109.156803},
\begin{equation}
 \hat H^{(2)}
 =-\frac{\hat A^\dagger\hat A}{E_+}
  -\frac{\hat A\hat A^\dagger}{E_-}.
\end{equation}
Collecting terms involving two distinct island
Majoranas and two distinct edge modes gives the
exchange Hamiltonian
\begin{align}
 \hat H_K
 &=\sum_{\alpha<\beta}\sum_{a<b}
 J_{\alpha\beta;ab}
 \hat\eta_\alpha\hat\eta_\beta
 \hat\gamma_b(0)\hat\gamma_a(0),
 \label{eq:general_exchange}\\
 J_{\alpha\beta;ab}
 &=2(E_+^{-1}+E_-^{-1})
 \mathrm{Re}\!\left(
 t_{\alpha a}^*t_{\beta b}
 -t_{\alpha b}^*t_{\beta a}
 \right).
 \label{eq:exchange_tensor}
\end{align}
The two contributions to $J_{\alpha\beta;ab}$ correspond to the two possible pairings of the island and edge indices. Terms with repeated indices give a constant or local Majorana bilinears. The latter correspond to Zeeman-like terms discussed in the main text. 

\subsection{Reduction to the isotropic Kondo model}

We now consider $M=M^\prime$ and tunneling amplitudes
that are real up to a common phase, which can be
absorbed into the definition of $\hat\varphi$.
In this case, the apparent complexity of the exchange
tensor in Eq.~(\ref{eq:exchange_tensor}) can be
substantially reduced by a change of Majorana basis.

To see this, suppose first that the columns of $t$
are mutually orthogonal,
\begin{equation}
 \sum_\alpha t_{\alpha a}t_{\alpha b}
 =s_a^2\delta_{ab}.
\end{equation}
The linear combinations
\begin{equation}
 \hat\eta'_a=\frac{1}{s_a}
 \sum_\alpha t_{\alpha a}\hat\eta_\alpha
\end{equation}
then satisfy the Majorana anticommutation relations
$\{\hat\eta'_a,\hat\eta'_b\}=2\delta_{ab}$, and
the tunneling operator becomes
$\hat A=\sum_a s_a\hat\eta'_a\hat\gamma_a(0)$.
Thus, each edge mode couples to a single Majorana
in the rotated island basis.

More generally, any real tunneling matrix admits a
singular-value decomposition
$t=O_d\,s\,O_c^T$, where $O_d$ and $O_c$ are
orthogonal matrices acting on the island and edge
Majoranas, respectively, and $s$ is diagonal.
For a point contact, we can first reflect the
coordinate of each left-moving edge mode about
the origin. The resulting co-propagating modes
with equal velocities have an orthogonally invariant
kinetic energy, allowing us to implement the rotation 
$O_c$. (We may always choose $\det O_d=+1$, by absorbing any required
reflection into the edge basis, thereby preserving the island parity.)

In the rotated basis, Eq.~(\ref{eq:general_exchange})
reduces to
\begin{equation}
 \hat H_K=\sum_{\alpha<\beta}
 J_{\alpha\beta}
 \hat\eta_\alpha\hat\eta_\beta
 \hat\gamma_\beta(0)\hat\gamma_\alpha(0),
 \qquad
 J_{\alpha\beta}
 =2(E_+^{-1}+E_-^{-1})s_\alpha s_\beta,
 \label{eq:diagonal_exchange}
\end{equation}
where we have suppressed the primes on the rotated
Majorana operators. Equal singular values
$s_\alpha=s$ give precisely the isotropic exchange
in Eq.~(\ref{eq:H-Kondo}), with
\begin{equation}
 \frac{J_K}{M}=2s^2(E_+^{-1}+E_-^{-1}).
\end{equation}
At the center of the Coulomb-blockade valley,
$J_K/M=4s^2/E_c$.

\subsubsection{Spatially separated contacts}

The reduction to a local Kondo Hamiltonian does
not require all tunneling contacts to coincide.
Suppose that tunneling to the island Majorana
$\hat\eta_\alpha$ occurs at position $x_\alpha$
along the edge~\cite{PhysRevB.94.235113}, so that
\begin{equation}
 \hat A=\sum_{\alpha,a}
 t_{\alpha a}\hat\eta_\alpha
 \hat\gamma_a(x_\alpha).
\end{equation}
For pairwise tunneling,
$t_{\alpha a}=t_\alpha\delta_{\alpha a}$,
the independent translations
$\hat\gamma'_\alpha(x)=
\hat\gamma_\alpha(x+x_\alpha)$ leave the free
edge Hamiltonian unchanged and bring all contacts
to the origin. This transformation is exact for
arbitrary separations and propagation directions
of the individual modes.

The same argument applies to
$t_{\alpha a}=t_\alpha O_{\alpha a}$ whenever
the free edge Hamiltonian is invariant under the
orthogonal transformation $O$, as is the case
for co-propagating modes with equal velocities.
We can then rotate and translate the edge fields
according to
\begin{equation}
 \hat\gamma'_\alpha(x)=
 \sum_a O_{\alpha a}\hat\gamma_a(x+x_\alpha),
\end{equation}
obtaining again
$\hat A=\sum_\alpha t_\alpha
\hat\eta_\alpha\hat\gamma'_\alpha(0)$.

For a generic tunneling matrix, several island
Majoranas may couple to the same propagating mode
at distinct positions. The corresponding separations
cannot, in general, be eliminated by a change of
coordinates. Nevertheless, at energies
$D\ll\hbar v/L$, where
$L=\max_{\alpha,\beta}|x_\alpha-x_\beta|$,
the edge fields can be expanded about a common
position. Spatial derivatives give corrections
suppressed by powers of $DL/(\hbar v)$.
A sufficient condition for a local description
of the Kondo crossover is therefore
$ L\ll\xi_K=\frac{\hbar v}{T_K}$. 
The parameters of the resulting local Hamiltonian
are understood to include the renormalization
above the scale $\hbar v/L$. 

\subsection{Exchange anisotropy and impurity degeneracy}

The stability of the isotropic Kondo model involves
two distinct questions. Does exchange anisotropy
decrease under renormalization? Can it generate
local interactions that lift the impurity degeneracy
before Kondo screening takes place?
The distinction between these two mechanisms was
emphasized in Ref.~\cite{Lotem2024} in the context
of symplectic and orthogonal Kondo models.

\subsubsection{Renormalization of diagonal exchange}

For the diagonal exchange in
Eq.~(\ref{eq:diagonal_exchange}), the weak-coupling
renormalization-group equations take the familiar
form~\cite{PhysRevLett.109.156803,
PhysRevLett.113.076401,B_ri_2013}
\begin{equation}
 \frac{d g_{\alpha\beta}}{d\ell}
 =\sum_{\mu\ne\alpha,\beta}
 g_{\alpha\mu}g_{\mu\beta},
 \label{eq:pairedRG}
\end{equation}
where $\ell=\ln(D_0/D)$ and
$g_{\alpha\beta}=g_{\beta\alpha}$ are dimensionless
exchange couplings, with a common density-of-states
factor absorbed into their definition.
For $M>2$, the isotropic antiferromagnetic coupling
grows according to $dg/d\ell=(M-2)g^2$, while
weak anisotropy decreases relative to the growing
isotropic coupling.

Diagonal exchange has a further important property.
Since each impurity generator
$\hat S_d^{(\alpha,\beta)}
=i\hat\eta_\alpha\hat\eta_\beta$
satisfies $(\hat S_d^{(\alpha,\beta)})^2=1$,
the contraction of two identical edge currents
at second order in exchange produces only a constant
shift of the impurity energy. Consequently, unequal
pairwise exchange couplings do not lift the impurity
degeneracy through this mechanism~\cite{Lotem2024}. 
This property does not extend to off-diagonal exchange anisotropy, discussed next. 

\subsubsection{General exchange tensor}

To examine off-diagonal exchange anisotropy, we write
Eq.~(\ref{eq:general_exchange}) as
\begin{equation}
 \hat H_K=\sum_B\hat X_B\hat S_c^B(0),
 \qquad
 \hat X_B=\sum_A J_{AB}\hat S_d^A,
\end{equation}
where $A=(\alpha,\beta)$ and $B=(a,b)$ label
antisymmetric pairs of island and edge indices,
respectively, and
$\hat S_c^{(a,b)}=i\hat\gamma_a\hat\gamma_b$.
The short-time contraction of two edge currents,
$\langle\hat S_c^B(\tau)\hat S_c^{B'}(0)\rangle
\propto\delta_{BB'}/\tau^2$,
generates a local contribution to the impurity
Hamiltonian of the form
\begin{equation}
 \delta\hat H_d\propto
 -\sum_B\hat X_B^2
 =-\frac12\sum_{A,A'}(JJ^T)_{AA'}
 \{\hat S_d^A,\hat S_d^{A'}\}.
 \label{eq:generated_impurity}
\end{equation} 
The short-time integral associated with this
contribution diverges linearly with the ultraviolet
cutoff, $\int_{1/D_0}^\infty d\tau/\tau^2=D_0$,
whereas the renormalization of exchange is
logarithmic. Consequently, the magnitude of the
generated impurity interactions depends on the
microscopic details of the contact and can
exceed the exponentially small Kondo temperature.

Although individual Majorana bilinears square to
the identity, their linear combinations need not.
For example,
\begin{equation}
 \left(Ji\hat\eta_1\hat\eta_2+
 J'i\hat\eta_3\hat\eta_4\right)^2
 =J^2+J'^2-2JJ'
 \hat\eta_1\hat\eta_2\hat\eta_3\hat\eta_4.
 \label{eq:J12+J34squared}
\end{equation}
Thus, a general exchange tensor can generate
four-Majorana interactions on the island.
Whether these interactions lift the impurity
degeneracy depends on the number of Majoranas
and the parity constraint.

The microscopic tunneling Hamiltonian places
additional restrictions on the exchange tensor.
In particular, for real tunneling amplitudes,
defining
$\hat\chi_a=\sum_\alpha t_{\alpha a}\hat\eta_\alpha$
gives, from Eq.~(\ref{eq:exchange_tensor}),
\begin{equation}
 \hat X_{ab}=
 i(E_+^{-1}+E_-^{-1})
 [\hat\chi_a,\hat\chi_b].
\end{equation}
Using
$\{\hat\chi_a,\hat\chi_b\}=2(t^Tt)_{ab}$,
we obtain
\begin{equation}
 \hat X_{ab}^2=
 4(E_+^{-1}+E_-^{-1})^2
 \left[
 (t^Tt)_{aa}(t^Tt)_{bb}-(t^Tt)_{ab}^2
 \right]\hat 1.
\end{equation}
Hence, the exchange generated by real tunneling
amplitudes preserves the impurity degeneracy
through Eq.~(\ref{eq:generated_impurity}), even
when it is off-diagonal in the original Majorana
basis. This provides a basis-independent explanation
of the protection found for diagonal exchange.

For complex tunneling amplitudes, writing
$t=t_R+it_I$ with $t_R$ and $t_I$ real,
Eq.~(\ref{eq:exchange_tensor}) gives the sum of
the exchange tensors generated separately by
$t_R$ and $t_I$. Although each contribution to
$\hat X_{ab}$ individually squares to a constant,
their anticommutator can contain four-Majorana
operators. The protection against impurity splitting
therefore does not extend  to arbitrary
complex tunneling amplitudes.

\subsubsection{Four-Majorana island}

The experimentally relevant case $M=M^\prime=4$ allows a stronger stability result, as can be seen from the example Eq.~(\ref{eq:J12+J34squared}). 
In a fixed parity sector,
\begin{equation}
 \hat\eta_1\hat\eta_2\hat\eta_3\hat\eta_4=p,
 \qquad p=\pm1,
\end{equation}
every product of four distinct island Majoranas
is a constant. Consequently, the contribution
in Eq.~(\ref{eq:generated_impurity}) cannot lift
the impurity degeneracy for any exchange tensor
$J_{AB}$, including those generated by complex
tunneling amplitudes.

The absence of an exchange-induced splitting of the
impurity multiplet does not by itself establish the
stability of the isotropic Kondo fixed point.
To address the latter question, we exploit the
equivalence of the four-Majorana impurity at fixed
parity to a spin-$1/2$ and analyze the scaling
dimensions of exchange perturbations at the
strong-coupling fixed point.

The parity constraint implies
$\hat\eta_1\hat\eta_2=-p\hat\eta_3\hat\eta_4$
and cyclic permutations of $1,2,3$.
The three independent impurity bilinears form
the spin operator
\begin{equation}
 \hat{\boldsymbol S}=
 -\frac{i}{2}(\hat\eta_2\hat\eta_3,
 \hat\eta_3\hat\eta_1,\hat\eta_1\hat\eta_2).
\end{equation}
Similarly, the six edge currents decompose into
two commuting triplets $\hat{\boldsymbol j}$ and $\hat{\boldsymbol j}'$ according to the current
algebra decomposition
$\mathrm{SO}(4)_1\simeq \mathrm{SU}(2)_1\times\mathrm{SU}(2)_1$~\cite{SciPostPhys.20.2.032}.

For isotropic exchange, the impurity parity selects
only one of the two triplets, giving the conventional
single-channel spin-$1/2$ Kondo model. 
Denoting the selected triplet by
$\hat{\boldsymbol j}$ and the other by
$\hat{\boldsymbol j}'$, the most general exchange Hamiltonian in the vicinity of the isotropic model reads
\begin{equation}
 \hat H_K=\sum_{i,j=1}^3\hat S_i
 \left[(g\delta_{ij}+\delta g_{ij})\hat j_j(0)
       +k_{ij}\hat j'_j(0)\right],
 \qquad g>0.
\end{equation}
The two perturbations have distinct physical
interpretations. Independent rotations of the
impurity spin and the first current triplet
diagonalize the matrix $g\delta_{ij}+\delta g_{ij}$,
reducing its anisotropy to the familiar spin
anisotropy of the antiferromagnetic single-channel
Kondo model, which flows toward isotropy.
The couplings $k_{ij}$ instead introduce an
additional screening channel. 

At the single-channel screened fixed point, the
leading boundary operator representing the impurity
spin has scaling dimension one. Its product with
a current of the second triplet therefore has
scaling dimension two, making the additional
couplings $k_{ij}$ irrelevant.

We conclude that for $M=M^\prime=4$, the screened
fixed point is stable against weak exchange
anisotropy of the general form in
Eq.~(\ref{eq:general_exchange}), provided that
direct splittings of the impurity doublet remain
small compared with $T_K$.

\section{Obtaining the Kondo temperature under the saddle-point approximation}
\label{supp:kondo-temp}
The partition function after performing a Hubbard--Stratonovich
transformation is
\begin{equation}
    \mathcal{Z}=\int\mathcal{D}\left(\gamma,\eta;\Delta\right)
    \exp\left\{
    -\int_{0}^{\beta}d\tau\,\left[
    \frac{1}{2}\sum_{k=-\infty}^{\infty}
    \sum_{\alpha=1}^{M}
    \gamma_{-k\alpha}
    \left(\partial_{\tau}+\epsilon_{k\alpha}\right)
    \gamma_{k\alpha}
    +\frac{1}{4}\sum_{\alpha=1}^{M}
    \eta_{\alpha}\partial_{\tau}\eta_{\alpha}
    +i\Delta\sum_{\alpha=1}^{M}
    \gamma_{\alpha}(0)\eta_{\alpha}
    +\frac{M\Delta^{2}}{2J_{K}}
    \right]\right\}.
\end{equation}

Before proceeding, we note that the kinetic Hamiltonian in real space is
\begin{equation}
    H_0=\frac{iv}{2}\sum_{\alpha=1}^M\sigma_\alpha
    \int_{-L/2}^{L/2}dx\,
    \hat\gamma_\alpha(x)\partial_x\hat\gamma_\alpha(x).
\end{equation}
A flavour-dependent change of spatial coordinates,
$\tilde{x}=\sigma_\alpha x$  removes the relative signs associated with the two
propagation directions. The kinetic Hamiltonian then takes the form
\begin{equation}
    H_0=\frac{iv}{2}\sum_{\alpha=1}^M
    \int_{-L/2}^{L/2}d\tilde{x}\,
    \hat\gamma_\alpha(\tilde{x})
    \partial_{\tilde{x}}\hat\gamma_\alpha(\tilde{x}).
\end{equation}
Since the transformation leaves the fields at the impurity position
unchanged, $\hat\gamma_\alpha(0)\to\hat\gamma_\alpha(0)$, the
hybridization term is also invariant. Hence, the mixed-chirality model
maps onto the fully chiral model, and the resulting partition function
and impurity thermodynamics are identical.

We now proceed by integrating out the fermionic fields. Note that since all fermions have $M$ flavors, integrating over them will yield an effective action $S_E$ for $\Delta$ with $M$ as a prefactor. Then, in the limit of large-$M$, this integral is dominated by the saddle-point value of the hybridization field $\bar\Delta$
\begin{align}
    \mathcal{Z}=\int\mathcal{D}\left(\Delta\right)e^{-MS_{E}\left(\Delta\right)}\approx e^{-MS_E(\bar\Delta)}.
\end{align}
\subsection{Deriving the consistency equation}
Let us define the effective partition function corresponding the effective action $\mathcal Z_E=\exp[-MS_E(\bar\Delta)]$. Then, at the saddle-point the variation of the effective action with respect to the hybridization field $\bar\Delta$ must be zero ${\delta MS_E(\bar\Delta)}/{\delta\bar\Delta}=0$, which yields the consistency relation for $\bar\Delta$:
\begin{align}
\frac{\int\mathcal{D}\left(\gamma,\eta\right)\,\left[i\sum_{\alpha=1}^M\hat{\gamma}_{\alpha}(0)\hat{\eta}_{\alpha}+\frac{M\bar\Delta}{J_{K}}\right]e^{-S\left(\gamma,\eta,\bar\Delta\right)}}{\int\mathcal{D}\left(\gamma,\eta\right)\,e^{-S\left(\gamma,\eta,\bar\Delta\right)}}&=0\\\left\langle i\sum_{\alpha=1}^M\hat{\gamma}_{\alpha}(0)\hat{\eta}_{\alpha}+\frac{M\bar\Delta}{J_{K}}\right\rangle 
    &=0.  
\end{align}
Assuming that the saddle-point is symmetric in SO($M$) flavors, we obtain $\bar{\Delta}=-iJ_{K}\left\langle \hat{\gamma}_{\alpha}\left(0\right)\hat{\eta}_{\alpha}\right\rangle $. We solve this equation by expressing the thermal expectation value in terms of the corresponding imaginary time $\tau $ Green's function
\begin{align}
    \bar{\Delta}=-iJ_KG^{\gamma\eta}_{0\alpha;\alpha}(\tau=0^+)&=-iJ_{K}\lim_{T\rightarrow0}T\sum_{\omega_{n}}G_{0\alpha;\alpha}^{\gamma\eta}\left(i\omega_{n}\right)e^{i\omega_{n}0^{+}}\\
    &=-iJ_K\lim_{T\to 0}T\sum_{\omega_n}\sqrt{\frac{2}{L}}\sum_{k=-\infty}^\infty G^{\gamma\eta}_{k\alpha;\alpha}(i\omega_n)e^{i\omega_n 0^+},\label{eq:app-saddle-point-eq-01}
\end{align}
where the second equality expresses the Green's function in the Matsubara frequency domain. 

\subsection{Determining imaginary time Green's functions}
Green's function in the imaginary time formalism is defined as  
\begin{align}
    G_{0\alpha,\alpha}^{\gamma\eta}(\tau)=-\sqrt\frac2{{L}}\sum_{k=-\infty}^\infty G^{\gamma\eta}_{k\alpha;\alpha}(\tau)&=-\sqrt\frac2{{L}}\sum_{k=-\infty}^\infty\langle{\mathrm{T}_{\tau}\{\hat{\gamma}_{k\alpha}(\tau)\hat{\eta}_{\alpha}(0)\}\rangle}  \\&\equiv-\sqrt\frac2{{L}}\sum_{k=-\infty}^\infty\langle{\mathrm{T}_{\tau}\{\hat{\gamma}_{k\alpha}(\tau)\hat{\eta}_{\alpha}\}}\rangle,
\end{align}
where $T_\tau\{\dots\}$ denotes time-ordering. The Green's function is obtained by solving its equation of motion
\begin{align}
    -\partial_{\tau}G_{k\alpha;\alpha}^{\gamma\eta}\left(\tau\right)&=\Theta\left(\tau\right)\left\langle \left[\hat{H},\hat{\gamma}_{k\alpha}\right]\left(\tau\right)\hat{\eta}_{\alpha}\right\rangle -\Theta\left(-\tau\right)\left\langle \hat{\eta}_{\alpha}\left[\hat{H},\hat{\gamma}_{k\alpha}\right]\left(\tau\right)\right\rangle\\
    &=\epsilon_{k}G_{k\alpha;\alpha}^{\gamma\eta}\left(\tau\right)+i\bar{\Delta}\sqrt{\frac{2}{L}}G_{\alpha;\alpha}^{\eta\eta}\left(\tau\right),\label{eq:app-G_gamma-eta_inter-01}
\end{align}
where the last line was obtained using the commutator $\left[\hat{H},\hat{\gamma}_{k\alpha}\right]=-\epsilon_{k}\hat{\gamma}_{k\alpha}+i\bar{\Delta}\sqrt{{2}/{L}}\hat{\eta}_{\alpha}$ was evaluated using the mean-field Kondo Hamiltonian. Furthermore, $G_{\alpha;\alpha}^{\eta\eta}(\tau)=-\langle\mathrm T_\tau \{\hat\eta_\alpha(\tau)\hat\eta_\alpha\}\rangle$ is the Green's function corresponding the impurity Majorana modes. 

The equation of motion in Eq.~(\ref{eq:app-G_gamma-eta_inter-01}) is Fourier transformed to the Matsubara frequency domain using $G(\tau)=\frac1\beta\sum_{n=-\infty}^\infty e^{-i\omega_n\tau}G(i\omega_n)$
\begin{align}
i\omega_{n}G_{k\alpha;\alpha}^{\gamma\eta}\left(i\omega_{n}\right)&=\epsilon_{k}G_{k\alpha;\alpha}^{\gamma\eta}\left(i\omega_{n}\right)+i\bar{\Delta}\sqrt{\frac{2}{L}}G_{\alpha;\beta}^{\eta\eta}\left(i\omega_{n}\right)\\
    G_{k\alpha;\alpha}^{\gamma\eta}\left(i\omega_{n}\right)&=i\bar{\Delta}\sqrt{\frac{2}{L}}\frac{1}{i\omega_{n}-\epsilon_{k}}G_{\alpha;\alpha}^{\eta\eta}\left(i\omega_{n}\right).\label{eq:app-G_gamma-eta_inter-02}
\end{align}
Solving this equation requires $G^{\eta\eta}_{\alpha;\alpha}(i\omega_n)$, which is also obtained in a similar fashion, i.e, solving the equation of motion corresponding $G^{\eta\eta}_{\alpha;\alpha}(\tau)$ and then transforming to the Matsubara frequency domain. Using $\left[\hat{H},\hat{\eta}_{\alpha}\right]=2i\bar{\Delta}\sqrt{{2}/{L}}\sum_{k=-\infty}^{\infty}\hat{\gamma}_{k\alpha}$
\begin{align}
    -\partial_{\tau}G_{\alpha;\alpha}^{\eta\eta}\left(\tau\right)&=\delta\left(\tau\right)\left\langle \left\{ \hat{\eta}_{\alpha},\hat{\eta}_{\alpha}\right\} \right\rangle +\Theta\left(\tau\right)\left\langle \left[\hat{H},\hat{\eta}_{\alpha}\right]\left(\tau\right)\hat{\eta}_{\alpha}\right\rangle -\Theta\left(-\tau\right)\left\langle \hat{\eta}_{\alpha}\left[\hat{H},\hat{\eta}_{\alpha}\right]\left(\tau\right)\right\rangle \\
    &=2\delta\left(\tau\right)-2i\bar{\Delta}\sqrt{\frac{2}{L}}\sum_{k=-\infty}^{\infty}G_{k\alpha;\alpha}^{\gamma\eta}\left(\tau\right).
\end{align}
Fourier transforming this result and using Eq.~(\ref{eq:app-G_gamma-eta_inter-02}) gives
\begin{align}
    i\omega_{n}G_{\alpha;\alpha}^{\eta\eta}\left(i\omega_{n}\right)&=2-2i\bar\Delta \sqrt{\frac2L}\sum_{k=-\infty}^\infty G_{k\alpha;\alpha}^{\gamma\eta}\left(i\omega_{n}\right)\\
    &=2-2i\bar\Delta \sqrt{\frac2L}\sum_{k=-\infty}^\infty\left[i\bar{\Delta}\sqrt{\frac{2}{L}}\frac{1}{i\omega_{n}-\epsilon_{k}}G_{\alpha;\alpha}^{\eta\eta}\left(i\omega_{n}\right)\right]\\
    &=2+\frac{4\bar\Delta^2}LG^{\eta\eta}_{\alpha;\alpha}(i\omega_n)\sum_{k=-\infty}^\infty\frac1{i\omega_n-\epsilon_k}.
\end{align}
Therefore,
\begin{equation}
    G_{\alpha;\alpha}^{\eta\eta}\left(i\omega_{n}\right)=\frac{2}{i\omega_n-\frac{4\bar\Delta^2}L\sum_{k=-\infty}^\infty\frac1{i\omega_n-\epsilon_k}},
\end{equation} which also determines $G^{\gamma\eta}_{k\alpha;\alpha}(i\omega_n)$.

This result can be simplified in the continuum limit $L\to\infty$ where
\begin{equation}
    \frac1L\sum_{k=-\infty}^\infty
\frac1{i\omega_n-\epsilon_k}=-i\pi\nu(0)\mathrm{sgn}(\omega_n)=-\frac{i}{2v}\mathrm{sgn}(\omega_n),\end{equation}
where $\nu(0)=1/2\pi v$ is the energy-independent density of states. Using the definition $\Gamma\equiv2\bar\Delta^2/v$, $G^{\eta\eta}_{\alpha;\alpha}(i\omega_n)$ is
\begin{equation}
    G_{\alpha;\alpha}^{\eta\eta}\left(i\omega_{n}\right)=\frac{2}{i\omega_n+i\Gamma\mathrm{sgn(\omega_n)}}.
\end{equation}

We will work with the spectral representation of The impurity Majorana Green's function
\begin{equation}
    G^{\eta\eta}_{\alpha;\alpha}(i\omega_n)=\int_{-\infty}^\infty d\Omega\frac{A_{\eta\eta}}{i\omega_n-\Omega}, \end{equation}
where the spectral weight is
\begin{align}
    A_{\eta\eta}(\Omega)&=-\frac1\pi\lim_{\delta\to0}\Im G^{\eta\eta}_{\alpha;\alpha}(\Omega-i\delta)
    \\&=\frac1\pi\frac{2\Gamma}{\Omega^2+\Gamma^2}.\label{eq:app-A-spectral}
\end{align}
\subsection{Solving the consistency equation}
We are now prepared to solve Eq.~(\ref{eq:app-saddle-point-eq-01}). Using Eq.~(\ref{eq:app-G_gamma-eta_inter-02}) together with the spectral representation of $G^{\eta\eta}_{\alpha;\alpha}$
\begin{align}
    \bar\Delta&=-iJ_{K}\lim_{T\to0}T\sum_{i\omega_{n}}\sqrt{\frac{2}{L}}\sum_{k=-\infty}^{\infty}\left[-i\bar{\Delta}\sqrt{\frac{2}{L}}\frac{1}{i\omega_{n}-\epsilon_{k}}G_{\alpha;\alpha}^{\eta\eta}\left(i\omega_{n}\right)\right]e^{i\omega_{n}0^{+}}\\
&=-2\bar{\Delta}J_{K}\lim_{T\to0}T\sum_{i\omega_{n}}\frac{1}{L}\sum_{k=-\infty}^{\infty}\int_{-\infty}^\infty d\Omega\frac{A_{\eta\eta}\left(\Omega\right)}{\left(i\omega_{n}-\epsilon_{k}\right)\left(i\omega_{n}-\Omega\right)}e^{i\omega_{n}0^{+}}.\label{eq:app-consistency-solve-01}
\end{align}
The Matsubara summations are evaluated: let $G_1(i\omega_n)=1/(i\omega_n-\Omega)$ and $G_2(i\omega_n)=1/(i\omega_n-\epsilon_k)$. Since $G_1$ and $G_2$ have poles at $\Omega$ and $\epsilon_k$, respectively, each with residue $1$, 
\begin{equation}
    \lim_{T\to0}T\sum_{i\omega_n}G_1(i\omega_n)G_2(i\omega_n)e^{i\omega_n0^+}=\frac{f(\Omega)-f(\epsilon_k)}{\Omega-\epsilon_k},
\end{equation}
where $f(x)$ is the Fermi distribution. Hence, Eq.~(\ref{eq:app-consistency-solve-01}) after rearrangement of terms becomes
\begin{align}
    \frac{1}{2J_K}&=-\frac{1}{L}\sum_{k=-\infty}^\infty\int_{-\infty}^\infty d\Omega \,A_{\eta\eta}(\Omega)\left[\frac{f(\Omega)-f(\epsilon_k)}{\Omega-\epsilon_k}\right]
    \\&=-\int_{-\infty}^\infty d\Omega A_{\eta\eta}(\Omega)\int d\epsilon \,\nu(\epsilon)\left[\frac{f(\Omega)-f(\epsilon)}{\Omega-\epsilon}\right],
\end{align}
where we converted the sum over momenta into an integral over energy weighted by the density of states $\nu(\epsilon)=\nu=1/2\pi v$, a constant for linear dispersion.

To evaluate the integrals, we consider a band of width $2D$ about the Fermi level $\epsilon_F=0$, such that $|\Omega|\sim\Gamma\ll D$. The energy integral is then restricted to this range and evaluated at $T=0$ for simplicity. Since the Fermi distruibution behaves like at step-function in this limit
\begin{align}
    \int_{-D}^{D}d\epsilon\,\nu\frac{f\left(\Omega\right)-f\left(\epsilon\right)}{\Omega-\epsilon}&=\nu\left[\int_{-D}^{D}d\epsilon\frac{\Theta\left(-\Omega\right)}{\Omega-\epsilon}-\int_{-D}^{D}d\epsilon\frac{\Theta\left(-\epsilon\right)}{\Omega-\epsilon}\right]\\&=\nu\bigg[\Theta\left(-\Omega\right)\ln\left|\frac{\Omega+D}{\Omega-D}\right|+\ln\left|\frac{\Omega}{\Omega+D}\right|\bigg]\\&\approx-\nu\ln\left|\frac{D}{\Omega}\right|.
\end{align}
In the last line, we utilized the fact $|\Omega|\ll D$. Finally, 
\begin{align}
    \frac{1}{2\nu J_K}&\approx \int_{-\infty}^{\infty}d\Omega\,\left(\frac{1}{\pi}\frac{2\Gamma}{\Omega^{2}+\Gamma^{2}}\right)\mathrm{ln}\left|\frac{D}{\Omega}\right|\\&= 2\ln\left|\frac{D}{\Gamma}\right|,
\end{align}
so that
\begin{equation}
    \Gamma\approx De^{-\frac{1}{4\nu J_K}}
\end{equation}
is the hybridization width. We identify the Kondo temperature with this width $T_K\sim \Gamma$, since $\Gamma$ is the only energy scale produced by the mean-field analysis.
\section{Calculating impurity entropy}
\label{supp: impurity-entropy}
Performing the Hubbard-Stratonovich transformation on the interaction term in Eq.~(\ref{eq:H-Kondo}) decouples it. The result is a Hamiltonian which is bilinear in fermionic fields. Therefore, evaluating the partition function is equivalent to simply integrating over Gaussian functions. Once that is done, other thermodynamic quantities, particularly impurity entropy, can be calculated. In what follows, we present explicit calculation of how integration over fermions is carried out and how relevant thermodynamic quantities are extracted from the result. We consider various combinations of $M$ and $M^\prime$.
\subsection{$M^\prime\geq M=2N$} \label{sec:app:M=2N}The full partition function under the saddle-point approximation is
\begin{equation}
    \mathcal{Z}=\int\mathcal{D}(\gamma,\eta)\,e^{-\int_0^\beta\,\mathcal L(\gamma,\eta,\bar\Delta)d\tau}, 
\end{equation}
where the Lagrangian is
\begin{align}
    \mathcal{L}(\gamma,\eta,\bar\Delta)&=\frac{1}{2}\sum_{k=-\infty}^{\infty}\sum_{\alpha=1}^{2N}\gamma_{-k\alpha}(\partial_{\tau}+\epsilon_{k})\gamma_{k\alpha}+\frac{1}{4}\sum_{\alpha=1}^{2N}\eta_{\alpha}\partial_{\tau}\eta_{\alpha}+{i\bar\Delta}\sqrt\frac2L\sum_{k=-\infty}^{\infty}\sum_{\alpha=1}^{{2N}}\gamma_{k\alpha}\eta_{\alpha}+\frac{{M\bar\Delta^2}}{2J_{K}}\\&\equiv \mathcal{L}_{2N}(\gamma,\eta,\bar\Delta).\label{eq:app-lag-01}
\end{align}
To integrate over the fermions, we will write the Lagrangian in Eq.~(\ref{eq:app-lag-01}) in a form more amenable for integration. To this end, we first write the summation over the SO$\left(M\right)$ flavors to represent a summation over physical degrees of freedom. The $M=2N$ Majorana operators, where $N=0,1,2,\dots$,  correspond to $N$ physical degrees of freedom. Therefore, we split the flavor index such that $\alpha\to\left(2i-1,2i\right)$, for $i=1,2,\dots,N$. The bilinears $A_\alpha B_\alpha$, where $A, B\in\{\gamma_{k},\eta\}$, can be written as $A_{\alpha}B_{\alpha}=A_{2i-1}B_{2i-1}+A_{2i}B_{2i}$. For example, 
\begin{equation}
\frac12\sum_{k=-\infty}^\infty\sum_{\alpha=1}^{2N}\gamma_{-k\alpha}(\partial_\tau+\epsilon_k)\gamma_{k\alpha}=\frac12\sum_{k=-\infty}^\infty\sum_{i=1}^N\left[\gamma_{-k,2i-1}(\partial_\tau+\epsilon_k)\gamma_{k,2i-1}+\gamma_{-k,2i}(\partial_\tau+\epsilon_k)\gamma_{k,2i}\right].\label{eq:gamma_2i-1_2i}
\end{equation}
We define complex fermions through pairs of Majorana operators 
\begin{align}
    \hat c_i(0)=&\frac12 \left[\hat\gamma_{2i-1}(0)+i\hat\gamma_{2i}(0)\right],\label{eq:c-fermion-def-pos}\\
    \hat f_i=&\frac12\left(\hat\eta_{2i-1}+i\hat\eta_{2i}\right).\label{eq:f-def}
\end{align} 
These complex fermions satisfy the expected anti-commutation relations, i.e., $\{\hat c^\dagger_{i}(0), \hat c_{j}(0)\}=\delta_{ij}$ and $\{\hat f^\dagger_i,\hat f_j\}=\delta_{ij}$We can Fourier transform Eq.~(\ref{eq:c-fermion-def-pos}) to obtain the relation in momentum space
\begin{equation}
    \hat c_{ki}=\frac{1}{\sqrt 2}\left(\hat\gamma_{k,2i-1}+i\hat\gamma_{k,2i}\right).
\end{equation} 

Using this, we write the terms in the Lagrangian as complex fermions. We begin by considering Eq.~(\ref{eq:gamma_2i-1_2i}): 
\begin{align}
    \gamma_{-k,2i-1}(\partial_{\tau}+\epsilon_{k})\gamma_{k,2i-1}&=\left[\frac{1}{\sqrt{2}}\left(c_{ki}^{\dagger}+c_{-ki}\right)\right](\partial_{\tau}+\epsilon_{k})\left[\frac{1}{\sqrt{2}}\left(c_{-ki}^{\dagger}+c_{ki}\right)\right]\\&=\frac{1}{2}\left[c_{ki}^{\dagger}(\partial_{\tau}+\epsilon_{k})c_{-ki}^{\dagger}+c_{ki}^{\dagger}(\partial_{\tau}+\epsilon_{k})c_{ki}+c_{-ki}(\partial_{\tau}+\epsilon_{k})c_{-ki}^{\dagger}+c_{-ki}(\partial_{\tau}+\epsilon_{k})c_{ki}\right],
\end{align}
and
\begin{align}
    \gamma_{-k,2i}(\partial_{\tau}+\epsilon_{k})\gamma_{k,2i}&=\left[\frac{i}{\sqrt{2}}\left(c_{ki}^{\dagger}-c_{-ki}\right)\right]\left(\partial_{\tau}+\epsilon_{k}\right)\left[\frac{i}{\sqrt{2}}\left(c_{-ki}^{\dagger}-c_{ki}\right)\right]\\&-\frac{1}{2}\left[c_{ki}^{\dagger}(\partial_{\tau}+\epsilon_{k})c_{-ki}^{\dagger}-c_{ki}^{\dagger}(\partial_{\tau}+\epsilon_{k})c_{ki}-c_{-ki}(\partial_{\tau}+\epsilon_{k})c_{-ki}^{\dagger}+c_{-ki}(\partial_{\tau}+\epsilon_{k})c_{ki}\right].
\end{align} Therefore,
\begin{align}
    \frac12\sum_{k=-\infty}^\infty\sum_{i=1}^N\left[\gamma_{-k,2i-1}(\partial_\tau+\epsilon_k)\gamma_{k,2i-1}+\gamma_{-k,2i}(\partial_\tau+\epsilon_k)\gamma_{k,2i}\right]=&\frac12\sum_{k=-\infty}^\infty\sum_{i=1}^N \left[c_{ki}^{\dagger}(\partial_{\tau}+\epsilon_{k})c_{ki}+c_{-ki}(\partial_{\tau}+\epsilon_{k})c_{-ki}^{\dagger}\right]\\
    =&\sum_{k=-\infty}^\infty\sum_{i=1}^N c_{ki}^{\dagger}(\partial_{\tau}+\epsilon_{k})c_{ki},
\end{align}
where the last line was obtained by using $\epsilon_{-k}=-\epsilon_k$ and the fact that the Lagrangian is being integrated over, so we can integrate by parts. Other terms can be similarly evaluated. The Lagrangian in terms of complex fermions is therefore
\begin{equation}
    \mathcal L(c^\dagger, f^\dagger,c,f)=\sum_{k=-\infty}^\infty\sum_{i=1}^Nc^\dagger_{ki}(\partial_\tau+\epsilon_k) c_{ki} + \sum_{i=1}^N f^\dagger_i\partial_\tau f_i+\frac{2\bar\Delta}{\sqrt L}\sum_{k=-\infty}^\infty\sum_{i=1}^N\left(c^\dagger_{k}f_i+f^\dagger_ic_{ki}\right),
    \label{eq:app-lag-02}
\end{equation}
where we defined $f_i\equiv if_i$. This Lagrangian corresponds to a basic single-channel resonant level model. Next, we define the spinor $\hat\psi_i=[(\hat c_{i}), \hat f_i]^\mathrm{T}$, where $(\hat c_{i})=(\hat{c}_{k_1i}, \hat{c}_{k_2i}, \dots )$. We also transform the spinor to the Matsubara domain with the relation
\begin{equation}
    \hat \psi_{i}(\tau)=\frac1{\beta}\sum_{n=-\infty}^\infty e^{-i\omega_n\tau}\hat\psi_{n,i},
\end{equation}
where we have made the $\tau$ dependence of $\hat\psi_i$ explicit. The Lagrangian therefore takes the form
\begin{equation}
    \mathcal L\left(\psi^\dagger,\psi\right)=\sum_{i=1}^N\hat \psi^\dagger_{ni}(-i\omega_n+\underbar h)\psi_{ni}, 
\end{equation}
where $\underbar h$ is given in Eq.~(\ref{eq:h}). Integrating over the fermions is now simply a matter of straightforward Gaussian integration. We find
\begin{equation}
    \mathcal Z=\prod_{n=-\infty}^\infty\prod_{i=1}^N \mathrm{det}(-i\omega_n + h)=\prod_{n=-\infty}^\infty\prod_{i=1}^N \mathrm{det} \left(\begin{array}{c|c}
-i\omega_n+\epsilon_{k}\delta_{kk^{\prime}} & \begin{array}{c}
\frac{2\bar{\Delta}}{\sqrt{L}}\end{array}\\
\hline \begin{array}{c}
\frac{2\bar{\Delta}}{\sqrt{L}}\end{array} & -i\omega_n
\end{array}\right).
\end{equation}
The determinant is evaluated using the Schur's complement determinant formula \cite{horn2013matrix}
\begin{equation}
    \text{det}\left(\begin{array}{cc}
D & C\\
B & A
\end{array}\right)=\text{det}D\,\text{det}\left[A-BD^{-1}C\right].
\end{equation}
Then,
\begin{align}
    \mathcal{Z}	=&\prod_{n=-\infty}^{\infty}\prod_{i=1}^{N}\left\{ \left[\prod_{k=-\infty}^{\infty}\left(-i\omega_{n}+\epsilon_{k}\right)\right]\left[-i\omega_{n}-\left(\begin{array}{ccc}
\frac{2\bar{\Delta}}{\sqrt{L}} & \frac{2\bar{\Delta}}{\sqrt{L}} & \dots\end{array}\right)\left(\begin{array}{ccc}
\frac{1}{-i\omega_{n}+\epsilon_{k_{1}}} & 0 & \dots\\
0 & \frac{1}{-i\omega_{n}+\epsilon_{k_{2}}} & \dots\\
\vdots & \vdots & \ddots
\end{array}\right)\left(\begin{array}{c}
\frac{2\bar{\Delta}}{\sqrt{L}}\\
\frac{2\bar{\Delta}}{\sqrt{L}}\\
\vdots
\end{array}\right)\right]\right\} \\
	=&\prod_{n=-\infty}^{\infty}\prod_{i=1}^{N}\left\{ \left[\prod_{k=-\infty}^{\infty}\left(-i\omega_{n}+\epsilon_{k}\right)\right]\left(-i\omega_{n}-\frac{4\bar{\Delta}^{2}}{L}\sum_{k=-\infty}^{\infty}\frac{1}{-i\omega_{n}+\epsilon_{k}}\right)\right\} .
\end{align}
The sum in the second term is evaluated. In the continuum limit $L\to \infty$ \cite{altland2023condensed},
\begin{align}
    \frac1L\sum_{k=-\infty}^\infty\frac1{-i\omega_n+\epsilon_k}=i\pi\nu(0)\mathrm{sgn}(\omega_n)=\frac{i}{2 v}\mathrm{sgn}(\omega_n),
\end{align}
where $\nu(0)=1/2\pi v$ is the energy-independent density of states. 

The free energy is obtained from the partition using $A=-T\ln \mathcal{Z}$
\begin{equation}
    \mathcal A=-TN\sum_{n=-\infty}^\infty\sum_{k=-\infty}^\infty\ln[-i\omega_n+\epsilon_k]-TN\sum_{n=-\infty}^\infty\ln\left[-i\omega_n-i\Gamma\mathrm{sgn}(\omega_n)\right],\label{eq:app-Atot}
\end{equation}
where $\Gamma\equiv2\bar\Delta^2/v$ is similar to the resonance width in the resonant-level model. The factor of $N$ appears as the coefficient to both terms since they are independent of the SO($M$) flavors. 

The first term in Eq.~(\ref{eq:app-Atot}) is simply the contribution from the conduction bath ($\mathcal A_\mathrm{bath}$); the second term encodes the effects due to the interaction between the impurity Majorana and the conduction bath ($\mathcal A_\mathrm{hyb}$), and is therefore the object of interest. To evaluate the Matsubara sums, we use the residue theorem to convert it to an integral in the complex plane, weighted by the fermionic Fermi distribution $n_F(z)$ since it has poles at $i\omega_n$. We find \cite{bruus_manybody_2004, coleman2015introduction} $\mathcal A_\mathrm{bath}=-N\sum_{k=-\infty}^\infty\ln\left[1+e^{-\epsilon_k/T}\right]$  and
\begin{align}
    \mathcal A_{\mathrm{hyb}}=N\oint_{\mathcal{C}} \frac{dz}{2\pi i}\,n_F(z)\ln\left[-z-i\,\mathrm{sgn}(\mathrm{Im}\,z)\Gamma\right],\label{eq:app=matsubara-inter-01}
\end{align}
where $\mathcal C$ encircles the poles of the Fermi function on the imaginary axis in the counterclockwise direction. It is then deformed outward such that it wraps around the branch cut of the logarithm along the real axis $[-D,D]$, picking up the discontinuity across the cut. This leaves an integral over that discontinuity,
\begin{equation}
\mathcal A_{\mathrm{hyb}} = N\int_{-D}^{D}\frac{dx}{2\pi i}\,n_F(x)\Big(\ln\left[-x-i\Gamma\right]-\ln\left[-x+i\Gamma\right]\Big)\label{eq:app=matsubara-inter-02},
\end{equation}
which reduces to an arctangent via $\ln(x+iy)=\ln(x^2+y^2)+i\arctan(y/x)$. Integrating by parts to move the derivative onto the arctangent gives
\begin{equation}
{\mathcal A}_\mathrm{hyb} = -NT\int_{-D}^{D}\frac{d x}{\pi}\,\ln\left(1+e^{-\beta x}\right)\frac{\Gamma}{ x^2+\Gamma^2} + \text{const}.\label{eq:Shyb-inter-02}
\end{equation}
The constant comes from the boundary term introduced when integrating by parts. In the limit $D/T\gg 1$, this boundary term approaches $\Gamma/\pi$, which is temperature-independent and therefore drops out of the entropy $S = -\partial_T \mathcal A$. Hence, we find the total entropy
\begin{align}
    S\left(\frac\Gamma T\right) = NS_{\mathrm{bath}}(T)+NS_{\mathrm{hyb}}\left(\frac\Gamma T\right),
\end{align}
where 
\begin{align}
    S_{\mathrm{hyb}}\left(\frac\Gamma T\right)=& \int_{-\infty}^{\infty}\frac{dx}{\pi}\,\frac{\partial}{\partial T}\left(T\ln\left[1+e^{-\beta x}\right]\right)\frac{\Gamma}{x^2+\Gamma^2}\\
    =&\int_{-\infty}^{\infty}\frac{dx}{\pi}\,s(x)\frac{\Gamma/T}{x^2+(\Gamma/T)^2},
\end{align}
where $s(x)=-f(x)\ln f(x) - [1-f(x)]\ln[1-f(x)]$ is the single-particle entropy. Impurity entropy is defined as the total entropy minus the entropy of the conduction band $S_\mathrm{imp}(\Gamma/T)=S(\Gamma/T)-S_\mathrm{bath}(T)$, which in this case is
\begin{equation}
    S_\mathrm{imp}\left(\frac{\Gamma}{T}\right)=NS_\mathrm{hyb}\left(\frac{\Gamma}{T}\right)\equiv S_{2N,\mathrm{imp}}\left(\frac{\Gamma}{T}\right).
\end{equation}

The calculations for other values of $M$ and $M^\prime$ follow similarly.

\subsection{$M^\prime\geq M=2N+1$} 
The Lagrangian when $M=2N+1$ is odd is
\begin{equation}
    \mathcal{L}(\gamma,\eta,\bar\Delta)=\mathcal{L}_{2N+1}(\gamma,\eta,\bar\Delta)=\mathcal L_{2N}(\gamma,\eta,\bar\Delta)+\mathcal L_1(\gamma,\eta,\bar\Delta),
\end{equation}
where $\mathcal L_{2N}$ is defined in Eq.~(\ref{eq:app-lag-01}) and $\mathcal L_1$ is the Lagrangian corresponding single Majorana modes at the edge and the impurity
\begin{equation}
    \mathcal L_1(\gamma,\eta,\bar\Delta)=\frac12\sum_{k=-\infty}^\infty \gamma_{-k}(\partial_\tau+\epsilon_k)\gamma_{k} +\frac14\eta\partial_\tau \eta+i\bar\Delta\sqrt\frac2L\sum_{k=-\infty}^\infty \gamma_{k}\eta.
\end{equation}
Since the fermionic operators enter the partition function as bilinears of anti-commuting Grassmann fields $[\mathcal L_{2N+1},\mathcal L_1]=0$, we can factorize the partition function as $\mathcal Z=\mathcal Z_{2N}\mathcal Z_1$. Then, the total entropy would be $S(\Gamma/T)=S_{2N}(\Gamma/T)+S_1(\Gamma/T)$. We already obtained $S_{2N}(\Gamma/T)$ in the previous section. In what follows, we will first evaluate $\mathcal{Z}_1$ and then use it to calculate the associated entropy $S_1(\Gamma/T)$. Finally, we will combine the result with $S_{2N}(\Gamma/T)$ to obtain the total entropy, and hence the impurity entropy for the $M^\prime\geq M=2N+1$ case. 

\subsubsection{Impurity entropy corresponding single Majorana mode}
We write $\mathcal L_1$ using complex fermions as follows: 1. since an odd number of Majorana modes cannot exist in a closed system, an auxiliary impurity Majorana $\phi$ is introduced, which has no term in the Hamiltonian. Then, we introduce an impurity complex fermion through $\hat f=\frac12(\phi+i\eta)$; 2. the conduction Majorana modes are restricted to have positive momenta only $k>0$ , which leads to anti-commutation relation $\{\gamma_k,\gamma_q\}=\delta_{kq}$, the same as complex fermions. Hence,
\begin{equation}
    \mathcal L_1(\gamma,\eta,\bar\Delta)=\sum_{k=0}^\infty \gamma_{k}^\dagger(\partial_\tau+\epsilon_k)\gamma_{k} +f^\dagger\partial_\tau f+i\bar\Delta\sqrt\frac2L\sum_{k=0}^\infty (\gamma_k^\dagger+\gamma_{k})(f^\dagger-f).
\end{equation}
Define the Nambu spinnor $\hat\psi=[(\hat\gamma, \hat\gamma^\dagger), \hat f, \hat f^\dagger]$, where $(\hat\gamma, \hat\gamma^\dagger)=(\hat\gamma_{k_1}, \hat\gamma_{k_2},\dots,\hat\gamma_{k_1}^\dagger, \hat\gamma_{k_2}^\dagger,\dots)$. Then, $\mathcal L_1$ written in terms of $\hat\psi$ in the Matsubara frequency domain is $\mathcal L_1=\frac12\sum_{n=-\infty}^\infty\psi^\dagger_n\underbar h_n\psi_n$, where the factor of $1/2$ due to Nambu doubling of the fields, and
\begin{equation}
\underbar{h}=\left(\begin{array}{cccc|cc}
-i\omega_{n}+\epsilon_{k_{1}} &  &  &  & i\bar{\Delta}\sqrt{\frac{2}{L}} & i\bar{\Delta}\sqrt{\frac{2}{L}}\\
 & \ddots &  &  & i\bar{\Delta}\sqrt{\frac{2}{L}} & i\bar{\Delta}\sqrt{\frac{2}{L}}\\
 &  & -i\omega_{n}-\epsilon_{k_{1}} &  & \vdots & \vdots\\
 &  &  & \ddots\\
\hline -i\bar{\Delta}\sqrt{\frac{2}{L}} & -i\bar{\Delta}\sqrt{\frac{2}{L}} & \dots &  & -i\omega_{n}&0\\
-i\bar{\Delta}\sqrt{\frac{2}{L}} & -i\bar{\Delta}\sqrt{\frac{2}{L}} & \dots &  & 0 & i\omega_{n}
\end{array}\right).
\end{equation}
The partition function is therefore $\mathcal{Z}_{1,\mathrm{Nambu}}=\sqrt{\mathcal{Z}_1}$, where $\mathcal{Z}_{1}=\prod_{n=-\infty}^\infty \mathrm{h_n}$. This determinant is evaluated similarly as before

\begin{align}
    \mathcal{Z}_1=&  \mathcal{Z}_\mathrm{bath}\prod_{n=-\infty}^\infty\mathrm{det}\left[\left(\begin{array}{cc}
        -i\omega_n & 0 \\
        0 & -i\omega_n
    \end{array}\right)-\frac{2\bar\Delta^2}L\left(\begin{array}{ccc}
        -1 & -1& \dots \\
        -1 & -1& \dots
    \end{array}\right)\left(\begin{array}{ccc}
        \frac{1}{-i\omega_n+\epsilon_k} &0&\dots  \\
        0 & \frac{1}{-i\omega_n-\epsilon_k}&\dots\\
         \vdots&0&\ddots
    \end{array}\right)\left(\begin{array}{cc}
        1 & 1 \\
        1 & 1 \\
        \vdots& \vdots 
    \end{array}\right)\right]\\
    =& \mathcal{Z}_\mathrm{bath}\prod_{n=-\infty}^\infty\mathrm{det}\left[\left(\begin{array}{cc}
        -i\omega_n & 0 \\
        0 & -i\omega_n
    \end{array}\right)-\frac{2\bar\Delta^2}L\sum_{k=0}^\infty\left(\frac{1}{-i\omega_n+\epsilon_k}+\frac{1}{-i\omega_n-\epsilon_k}\right)\left(\begin{array}{cc}
        1 &1  \\
        1 &1
    \end{array}\right)\right]\\
    =& \mathcal{Z}_\mathrm{bath}\prod_{n=-\infty}^\infty\mathrm{det}\left[\left(\begin{array}{cc}
        -i\omega_n & 0 \\
        0 & -i\omega_n
    \end{array}\right)-\frac{2\bar\Delta^2}L\sum_{k=-\infty}^\infty\frac{1}{-i\omega_n+\epsilon_k}\left(\begin{array}{cc}
        1 &1  \\
        1 &1
    \end{array}\right)\right]\\
    =& \mathcal{Z}_\mathrm{bath}\prod_{n=-\infty}^\infty\mathrm{det}\left[\left(\begin{array}{cc}
        -i\omega_n & 0 \\
        0 & -i\omega_n
    \end{array}\right)-\frac12i\Gamma\mathrm{sgn}(\omega_n)\left(\begin{array}{cc}
        1 &1  \\
        1 &1
    \end{array}\right)\right]\\
=&\mathcal{Z}_\mathrm{bath}\prod_{n=-\infty}^\infty (-i\omega_n)[-i\omega_n-i\Gamma \mathrm{sgn}(\omega_n)].
\end{align}
where we defined $\Gamma=2\bar\Delta^2/v$ as before. The associated free energy is $\mathcal A_1=-T\ln\mathcal{Z}_{1,\mathrm{Nambu}}=-\frac T2\ln\mathcal  Z_1$:
\begin{equation}
    \mathcal A_1=\mathcal{A}_\mathrm{bath}(T)-\frac 
 T2\sum_{n=-\infty}^\infty\ln(i\omega_n)-\frac T2\sum_{n=-\infty}^\infty\ln[-i\omega_n-i\Gamma\mathrm{sgn}(\omega_n)]
.\label{eq:app-SO1-inter-05}\end{equation}

We evaluate the sums in Eq.~(\ref{eq:app-SO1-inter-05}): the first sum is \cite{bruus_manybody_2004}
\begin{align}
    -T\sum_{n=-\infty}^\infty \ln(i\omega_n)=&-T\lim_{\delta\to0}\sum_{n=-\infty}^\infty \ln(i\omega_n-\delta)\\
    =&-T\lim_{\delta\to 0}\ln\left(1+e^{-\delta/T}\right)\\
    =&-T\ln 2.
\end{align}
The evaluation of the second sum was already discussed in Sec.~\ref{sec:app:M=2N}.

Hence,
\begin{equation}
    {\mathcal{A}}_1=\mathcal{A}_\mathrm{bath} -\frac T2\ln 2-\frac T2\int_{-\infty}^\infty \frac{dx}{\pi}\ln\left(1+e^{-x}\right)\frac{\Gamma}{x^2+\Gamma^2} +\mathrm{const.},
\end{equation}
and,
\begin{equation}
    S_{1,\mathrm{imp}}\left(\frac\Gamma T\right)=\frac12\ln2+\frac12S_\mathrm{hyb}\left(\frac\Gamma T\right).
\end{equation}
Therefore, finally, we obtain the impurity entropy of the $M^\prime\geq M=2N+1$ case
\begin{align}
    S_{\mathrm{imp}}\left(\frac\Gamma T\right)&=S_{2N,\mathrm{imp}}\left(\frac\Gamma T\right)+S_{1,\mathrm{imp}}\left(\frac\Gamma T\right)\\&=\frac12\ln 2+ \left(N+\frac12\right)S_\mathrm{hyb}\left(\frac\Gamma T\right).
\end{align}
\subsection{$M^\prime <M$}
\label{app:subsec:Mprime_less_M}
When $M^\prime < M$, $M-M^\prime$ modes at the impurity always remain uncoupled so that the Lagrangian splits as $\mathcal L=\mathcal L_{M^\prime} + \mathcal L_{M-M^\prime}^0$, where $\mathcal L_{M-M^\prime}^0=\int_0^\beta d\tau\sum_{\alpha=1}^{M-M^\prime} \eta_\alpha\partial_\tau\eta_\alpha$ is the Lagrangian of the uncoupled modes at the impurity. These uncoupled Majorana modes contribute to the impurity entropy, with the precise contribution depending on the parity of $M$ and $M^\prime$.
\paragraph{\textbf{Case 1}: $M^\prime=2N^\prime$ and $M=2N$ --}
In this case, $2N^\prime$ modes at the edge couple to $2N^\prime$ modes at the impurity, leaving $2(N-N^\prime)$ modes uncoupled at the impurity. The Lagrangian is therefore $\mathcal{L}=\mathcal L_{2N^\prime}+\mathcal L^0_{2(N-N^\prime)}$, and so the total entropy is $S(\Gamma/T)=N^\prime S_\mathrm{bath}+N^\prime S_\mathrm{hyb}(\Gamma/T)+(N-N^\prime)\ln2$. The impurity entropy is then $S_\mathrm{imp}(\Gamma/T)=N^\prime S_\mathrm{hyb}(\Gamma/T)+(N-N^\prime)\ln2$.

\paragraph{\textbf{Case 2:} $M^\prime=2N^\prime+1$ and $M=2N$ -- }
In this case, there are $2N^\prime+1$ modes at the edge couple to $2N^\prime+1$ modes at the impurity, leaving $2(N-N^\prime)-1$ modes uncoupled at the impurity. Therefore, the impurity entropy is $S_\mathrm{imp}(\Gamma/T)=(N^\prime+\tfrac12)S_\mathrm{hyb}(\Gamma/T)+(N-N^\prime-\tfrac12)\ln2$.

\paragraph{\textbf{Case 3:} $M^\prime=2N^\prime$ and $M=2N+1$ -- }
In this case, $2N^\prime$ modes at the edge couple to $2N^\prime$ modes at the impurity, leaving $2(N-N^\prime)+1$ modes uncoupled at the impurity. We include a spectator Majorana at the impurity for a well-defined Hilbert space, and so the impurity entropy is $S_\mathrm{imp}(\Gamma/T)=N^\prime S_\mathrm{hyb}(\Gamma/T)+(N-N^\prime+1)\ln2$.
\paragraph{\textbf{Case 4:} $M^\prime=2N^\prime+1$ and $M=2N+1$ -- }
In this case, $2N^\prime+1$ modes at the edge couple to $2N^\prime+1$ modes at the impurity, leaving $2(N-N^\prime)$ modes uncoupled at the impurity. Therefore, the impurity entropy is $S_\mathrm{imp}(\Gamma/T)=\left(N^\prime+\tfrac12\right) S_\mathrm{hyb}(\Gamma/T)+\left(N-N^\prime+\tfrac12\right)\ln2$.
\section{Obtaining the asymptotic behavior of $S_\mathrm{hyb}$}
\label{supp:Shyb-asymptotes}
In this section, we will find the asymptotic behavior of the hybridization entropy $S_\mathrm{hyb}(\Gamma/T)$ [see Eq.~(\ref{eq:S-hyb})]. 
\subsection{Limit 1: $\Gamma/T\to0$}
Let $\delta\equiv \Gamma/T$ and also define $h(x)=-s(x)+\ln2 $. Then, 
\begin{align}
    \lim_{\delta\to0}S_\mathrm{hyb}=&\lim_{\delta\to0}\int_{-\infty}^\infty \frac{dx}{\pi}\left[\ln2-h(x)\right] \frac{\delta}{x^2+\delta^2}\\
    =& \lim_{\delta\to0}\int_{-\infty}^\infty \frac{dx}{\pi}\ln2\frac\delta{x^2+\delta^2}-\lim_{\delta\to0}\int_{-\infty}^\infty \frac{dx}{\pi}h(x)\frac{\delta}{x^2+\delta^2}.
\end{align}
Using the normalization of a Lorentzian distribution
\begin{equation}
    \int_{-\infty}^\infty \frac{dx}{\pi} \frac{\delta}{x^2+\delta^2}=1,
\end{equation}
we find that the first term  simplifies to $\ln2$. In the second term, we decompose the Lorentzian
\begin{equation}
    \frac{1}{x^2+\delta^2}=\frac1{x^2}-\frac{\delta^2}{x^2(x^2+\delta^2)}.\label{eq:lorentzian-decomp}
\end{equation}
Then, in the limit of small $\delta$, the first term in Eq.~(\ref{eq:lorentzian-decomp}) gives the leading order behavior, which we will calculate next
\begin{equation}
    \lim_{\delta\to0}S_\mathrm{hyb}\approx\ln2-\delta\int_{-\infty}^\infty \frac{dx}{\pi}\frac{h(x)}{x^2}+\dots\label{eq:app-asymptotics-inter02}
\end{equation}
Note that the integrand in Eq.~(\ref{eq:app-asymptotics-inter02}) remains finite when $x\to\pm\infty$ and at $x=0$. To see the latter, we expand $h(x)$ about $x=0$: $\lim_{x\to0} h(x)=\ln2-\lim_{x\to0} s(x)$, where approaching $x$ from either direction establishes the limit, for $s(x)$ is an even function. Using the form $s(x)= \ln(1+e^{-x})+x/(1+e^x)$ of the single-particle entropy, we find
\begin{align}
    \lim_{x\to0}s(x)\approx&\left(\ln2-\frac x2+\frac{x^2}8+\dots\right)+\left(\frac x2-\frac {x^2}4+\dots\right)\\
    =&\ln2-\frac{x^2}8,
\end{align} and hence, $\lim_{x\to0}h(x)/x^2\approx 1/8$.

We integrate by parts 
\begin{equation}
    \int_{-\infty}^\infty \frac{dx}\pi \frac{h(x)}{x^2}=\int_{-\infty}^\infty \frac{dx}\pi\frac{h^\prime(x)}{x},
\end{equation}
where $h^\prime(x)=-s^\prime(x)=xe^x/(1+e^x)^2$. Consequently, $h^\prime(x)/x=e^x/(1+e^x)^2=\tfrac14 \mathrm{sech}^2\left(\tfrac x2\right)$, whose integral over the range $(-\infty,\infty)$ is normalized. Hence, finally we obtain
\begin{align}
    \lim_{\delta\to0}S_\mathrm{hyb}\approx \ln2-\frac\delta\pi=\ln2-\frac1\pi\frac\Gamma T.
\end{align}
This asymptotic behavior was sketched in Fig.~\ref{fig:Shyb} of the main text. 
\subsection{Limit 2: $\Gamma/T\to\infty$}
The Lorentzian in Eq.~(\ref{eq:S-hyb}) expanded in powers of $T/\Gamma$ is
\begin{equation}
    \frac{\Gamma/T}{x^2+(\Gamma/T)^2}\approx \frac1{\Gamma/T}\left[1-\left(\frac{x}{\Gamma/T}\right)^2+\dots\right].
\end{equation}
Then, to the first order
\begin{equation}
    \lim_{\Gamma/T\to\infty}S_\mathrm{hyb}\left(\frac\Gamma T\right)\approx\frac{2}{\Gamma/T}\int_{0}^\infty \frac{dx}{\pi}s(x),\label{eq:asymptotics-inter03}
\end{equation}
where we have exploited the evenness of the entropy function $s(x)$ to restrict the integral to the positive real line. Using the expansions
\begin{align}
    \ln\left(1+e^{-x}\right)=&\sum_{n=1}^\infty\frac{(-1)^{n+1}}{n} e^{-nx},\\
    \frac{1}{1+e^x}=&\sum_{n=0}^\infty (-1)^ne^{-(n+1)x}
    =\sum_{n=1}^\infty (-1)^{n+1}e^{-nx},
\end{align}
we evaluate the integral over $s(x)$
\begin{align}
    \lim_{\Gamma/T\to\infty}S_\mathrm{hyb}\left(\frac{\Gamma}{T}\right)\approx&\frac{2}{\Gamma/T}\sum_{n=1}^\infty (-1)^{n+1}\int_{0}^\infty \frac{dx}{\pi}\left(\frac{e^{-nx}}{n}+xe^{-nx}\right)\\
    =&  \frac{1}{\Gamma/T}\frac\pi3,
\end{align}
where we used $\sum_{n=1}^\infty(-1)^{n+1}/n^2=\pi^2/12$ to simplify the result.
\section{Exact solution for $M=2$} We now turn to $M=M'=2$, which the large-$M$ saddle-point approximation cannot treat, but which can be solved exactly. In this case the interaction reduces to $\hat H_K=\tfrac{J_K}{2}\,\hat\eta_1\hat\eta_2\hat\gamma_2(0)\hat\gamma_1(0)$. The operator $\hat\eta_1\hat\eta_2$ commutes with $\hat H$, so the island parity $P_\eta=i\hat\eta_1\hat\eta_2=\pm1$ is conserved. 
If the island parity is fixed by the charging energy, the impurity entropy becomes zero. 
Below, we average over both parity sectors. 
The Hamiltonians in the two parity sectors $\hat H_\pm$ are related by the unitary transformation $\hat U$ that sends $\hat\gamma_1\to-\hat\gamma_1$, and therefore have identical spectra. Within each sector, we introduce the complex fermion $\hat c(0)=\tfrac12[\hat\gamma_1(0)+i\hat\gamma_2(0)]$, and the Hamiltonian becomes that of a free electron gas scattering off a local, structureless potential,
\begin{equation}
\hat H=\sum_{k=-\infty}^{\infty}\epsilon_k\,\hat c^\dagger_k\hat c_k+J_K P_\eta\,\hat c^\dagger(0)\hat c(0)+\mathrm{const}.
\end{equation}
This quadratic Hamiltonian is exactly solvable: the scattering shifts the itinerant levels, $\epsilon_k\to E_k=\epsilon_k+\delta(\varepsilon_J)$, with $\delta(\varepsilon_J)=(P_\eta\varepsilon_0/\pi)\arctan(\pi\varepsilon_J/\varepsilon_0)$, where $\varepsilon_0=2\pi v/L$ is the level spacing and $\varepsilon_J=J_K/L$ is the scattering energy.

If the parity is unconstrained, the partition function is $\mathcal{Z}=\mathcal{Z}_++\mathcal{Z}_-=2\mathcal{Z}_+=2\prod_{k=-\infty}^\infty\left(1+e^{-E_k/T}\right)$, and the entropy is $S=\partial_T(T\ln\mathcal{Z})$. Subtracting the bath entropy gives the impurity entropy $S_\mathrm{imp}=S-S_\mathrm{bath}=\ln 2+(s_+-S_\mathrm{bath})$,
where $s_+=\partial_T\,\left[T\sum_{k=-\infty}^\infty\ln\left(1+e^{-E_k/T}\right)\right]$ and $S_\mathrm{bath}$ is the same expression with $E_k\to\epsilon_k$. For $\varepsilon_0/T\ll1$, the difference $s_+-S_\mathrm{bath}$ vanishes for all $\varepsilon_J/T$ up to $\mathcal{O}(\varepsilon_0/T)$ corrections, so $S_\mathrm{imp}=\ln2+\mathcal{O}(\varepsilon_0/T)$. When the island parity is unconstrained, the impurity thus remains decoupled from the bath, acting merely as a scatterer, and retains the entropy of an isolated qubit. 
\section{The effect of introducing a Zeeman coupling}
\label{supp:Zeeman}
We now investigate the effects of including a single Zeeman field in the Kondo Hamiltonian under the saddle-point approximation. We assume there is a finite coupling between only two impurity Majoranas $\hat\eta_1$ and $\hat\eta_2$. Then, there are three distinct cases to consider: 1. either $M\leq M^\prime$, or $M>M^\prime$ with both $\hat\eta_1$ and $\hat\eta_2$ coupled to the bath, and have widths $\Gamma_1=\Gamma_2=\Gamma$; 2. $M>M^\prime$, and neither $\hat\eta_1$ nor $\hat\eta_2$ couple to the bath, so that $\Gamma_1=\Gamma_2=0$; and, 3. $M>M^\prime$, and $\hat\eta_1$ couples to the bath, but $\hat\eta_2$ does not. These cases will be addressed separately in what follows.

\subsection{Case 1: $\hat\eta_1$ and $\hat\eta_2$ couple to the bath}
The Zeeman coupling in terms of complex fermions using the definition in Eq.~(\ref{eq:f-def}) is $\hat H_Z=\epsilon_z\hat f^\dagger_1\hat f_1$ up to some additive constants, where $\epsilon_z=2h_{12}$. The Lagrangian in Eq.~(\ref{eq:app-lag-02}) therefore modifies as $\mathcal{L}(c^\dagger,f^\dagger,c,f)\to \mathcal{L}_{1z}(c^\dagger,f^\dagger,c,f;\epsilon_z)+\mathcal{L}_{N-1}(c^\dagger,f^\dagger,c,f)$, where
\begin{align}
    \mathcal{L}_{1z}(c^\dagger,f^\dagger,c,f;\epsilon_z)=& \sum_{k=-\infty}^\infty c^\dagger_{k1}(\partial_\tau+\epsilon_k) c_{k1}+f^\dagger_1(\partial_\tau+\epsilon_z)f_1+\frac{2\bar\Delta}{\sqrt L}\sum_{k=-\infty}^\infty \left(c^\dagger_{k1}f_1+f^\dagger_1c_{k1}\right),\\
    \mathcal{L}_{N-1}(c^\dagger,f^\dagger,c,f)=&\sum_{k=-\infty}^\infty\sum_{i=2}^N c^\dagger_{ki}(\partial_\tau+\epsilon_k) c_{ki}+\sum_{i=2}^Nf^\dagger_i\partial_\tau f_i+\frac{2\bar\Delta}{\sqrt L}\sum_{k=-\infty}^\infty\sum_{i=2}^N\left(c^\dagger_{ki}f_i+f^\dagger_ic_{ki}\right),\label{app:eq:L_n-1}
\end{align} can be independently integrated over to obtain the partition function
\begin{equation}
    \mathcal Z=\prod_{n=-\infty}^\infty \mathrm{det}\left[\begin{array}{c|c}
(-i\omega_n+\epsilon_{k})\delta_{kk^{\prime}} & \begin{array}{c}
\frac{2\bar{\Delta}}{\sqrt{L}}\end{array}\\
\hline \begin{array}{c}
\frac{2\bar{\Delta}}{\sqrt{L}}\end{array} & -i\omega_n+\epsilon_z
\end{array}\right]\times\prod_{n=-\infty}^\infty\prod_{i=2}^N \mathrm{det} \left[\begin{array}{c|c}
(-i\omega_n+\epsilon_{k})\delta_{kk^{\prime}} & \begin{array}{c}
\frac{2\bar{\Delta}}{\sqrt{L}}\end{array}\\
\hline \begin{array}{c}
\frac{2\bar{\Delta}}{\sqrt{L}}\end{array} & -i\omega_n
\end{array}\right].
\end{equation}

The free energy is $\mathcal{A}=\mathcal A_{z,1}(\epsilon_z,\Gamma, T)+\mathcal A_{N-1}(\Gamma,T)$. Here, only the first term $\mathcal A_{z,1}(\epsilon_z,\Gamma, T)=\mathcal A_\mathrm{bath}(T)+\mathcal{A}_{z,\mathrm{hyb}}(\epsilon_z/T,\Gamma/T)$ includes the effects of the Zeeman coupling; the second term is identical to Eq.~(\ref{eq:app-Atot}) except for the coefficient, which modifies according to $N\to N-1$.

The Zeeman field dependent hybridization free energy is
\begin{align}
    \mathcal{A}_{z,\mathrm{hyb}}\left(\frac{\epsilon_z}{T},\frac\Gamma T\right)=&-T\sum_{n=-\infty}^\infty \ln\left[-i\omega_n+\epsilon_z-i\Gamma\mathrm{sgn}(\omega_n)\right]\\
    =&-T\int_{-\infty}^\infty \frac{dx}{\pi} \ln\left[1+e^{-x/T}\right]\frac{\Gamma}{(x-\epsilon_z)^2+\Gamma^2},
    \end{align}
where the last line was obtained by evaluating the Mastubara sums in a manner similar to the presented in Eqs.~(\ref{eq:app=matsubara-inter-01})-(\ref{eq:Shyb-inter-02}). Finally, using this result, we calculate the impurity entropy, which is $S_\mathrm{imp}(\epsilon_z/T,\Gamma/T)=S_{z,\mathrm{hyb}}(\epsilon_z/T,\Gamma/T)+(N-1)S_\mathrm{hyb}(\Gamma/T)$, where 
\begin{equation}
    S_{z,\mathrm{hyb}}\left(\frac{\epsilon_z}{T},\frac\Gamma T\right)=\int_{-\infty}^\infty \frac{dx}{\pi} s(x)\frac{\Gamma/T}{(x-\epsilon_z/T)^2+(\Gamma/T)^2},
\end{equation}
the hybridization entropy encoding the effects of the Zeeman coupling, which are also illustrated in Fig.~\ref{fig:Shyb-zeeman}.
\begin{figure}
    \centering
    \includegraphics[width=0.5\linewidth]{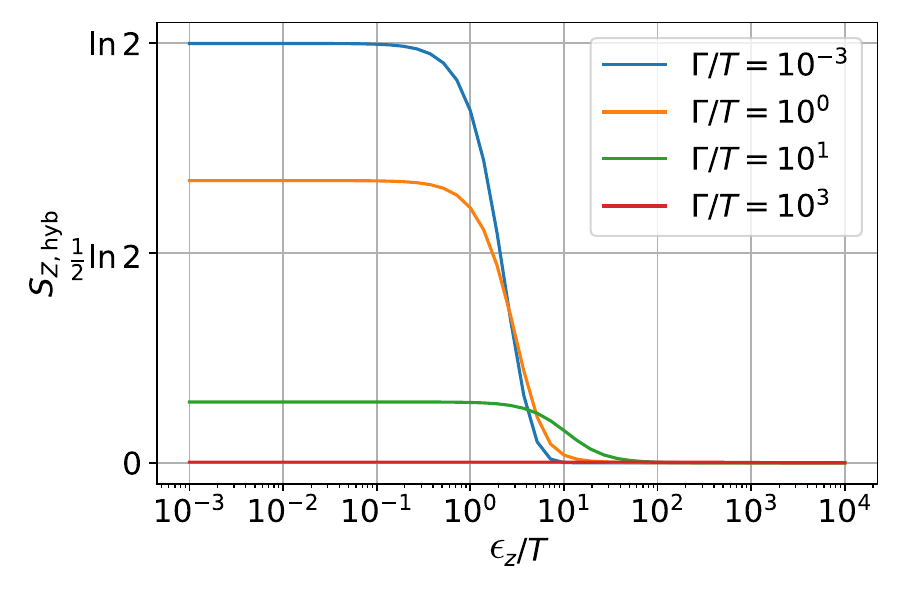}
    \caption{Hybridization entropy affected by the Zeeman field is plotted for various values of the hybridization width $\Gamma/T$. For $\epsilon_z/T\ll 1$, $S_{z,\mathrm{hyb}}=S_\mathrm{hyb}$. However, as $\epsilon_z/T$ increases, the Zeeman-coupled Majorana modes move to finite energy and get removed from the low-energy theory, causing their entropy to decrease to zero. }
    \label{fig:Shyb-zeeman}
\end{figure}
\subsection{Case 2: Neither $\hat\eta_1$ nor $\hat\eta_2$ couples to the bath}
For this case to be realized, we must have $M-M^\prime>2$. Let us assume for simplicity that $M^\prime=2N^\prime$ and $M=2N$. Then, following the result presented in \ref{app:subsec:Mprime_less_M}, the impurity entropy is $S_{\mathrm{imp}}(\Gamma/T,\epsilon_Z/T)=N^\prime S_\mathrm{hyb}(\Gamma/T) +(N-N^\prime-1)\ln2+S_1(\epsilon_z/T)$, where $S_1(\epsilon_Z/T)=\partial_T \left[T\ln\left(1+e^{-\epsilon_Z/T}\right)\right]$. Note that in the limit of $\epsilon_Z/T\to\infty$, $S_1(\epsilon_Z/T)\to0$, resulting in the impurity entropy in the the large-$\Gamma/T$ case to be reduced by $\ln2$. In other words, the Zeeman coupling lifts the degeneracy associated with the two uncoupled Majorana modes, thereby reducing the impurity entropy by $\ln 2$.

\subsection{Case 3: $\hat\eta_1$ couples to the bath, while $\hat\eta_2$ does not}
\label{app:eta-eta-coupling-3case}
We now consider the case where the Zeeman field couples two impurity Majorana modes, one of which hybridizes with the bath, while the other one does not. The Lagrangian again modifies as $\mathcal{L}(c^\dagger,f^\dagger,c,f)\to\mathcal{L}_{1z}(c^\dagger,f^\dagger,c,f; \epsilon_z)+\mathcal{L}_{N-1}(c^\dagger,f^\dagger,c,f)$, where $\mathcal{L}_{N-1}$ contains the remaining impurity Majoranas, not all of which couple to the bath since $M>M^\prime$, and
\begin{align}
    \mathcal{L}_{1z}\left(\gamma,\eta;\epsilon_{Z},\bar{\Delta}\right)=\sum_{k=0}^{\infty}\gamma_{k}^{\dagger}\left(\partial_{\tau}+\epsilon_{k}\right)\gamma_{k}+f^{\dagger}\left(\partial_{\tau}-\epsilon_{Z}\right)f+i\bar{\Delta}\sqrt{\frac{2}{L}}\sum_{k=0}^{\infty}\left(\gamma_{k}^{\dagger}+\gamma_{k}\right)\left(f^{\dagger}+f\right).
\end{align}
In the Nambu basis $\mathcal{L}_{1z}=\tfrac12\sum_{n=-\infty}^\infty\psi_n^\dagger\underbar{\text{h}}\psi_n$, where $\psi=\left[\left(\gamma,\gamma^{\dagger}\right),f,f^{\dagger}\right]^{T}$ as before, and 
\begin{equation}
\underbar{h}=\left(\begin{array}{cccc|cc}
-i\omega_{n}+\epsilon_{k_{1}} &  &  &  & i\bar{\Delta}\sqrt{\frac{2}{L}} & i\bar{\Delta}\sqrt{\frac{2}{L}}\\
 & \ddots &  &  & i\bar{\Delta}\sqrt{\frac{2}{L}} & i\bar{\Delta}\sqrt{\frac{2}{L}}\\
 &  & -i\omega_{n}-\epsilon_{k_{1}} &  & \vdots & \vdots\\
 &  &  & \ddots\\
\hline -i\bar{\Delta}\sqrt{\frac{2}{L}} & -i\bar{\Delta}\sqrt{\frac{2}{L}} & \dots &  & -i\omega_{n}-\epsilon_{Z}&0\\
-i\bar{\Delta}\sqrt{\frac{2}{L}} & -i\bar{\Delta}\sqrt{\frac{2}{L}} & \dots &  & 0 & i\omega_{n}+\epsilon_{Z}
\end{array}\right).
\end{equation}
The two Lagrangians can be independently integrated over to obtain the partition function $\mathcal{Z}=\mathcal{Z}_{N-1}\sqrt{\mathcal{Z}_{1z}}$, where $\mathcal{Z}_{1z}$ encodes the effects due to the Zeeman coupling. We focus our attention on this term alone and simplify it to
\begin{equation}
\mathcal{Z}_{1z}=\mathcal{Z}_\mathrm{bath}\prod_{n=-\infty}^\infty \left[-\left(\omega_n^2+\Gamma|\omega_n|+\epsilon_Z^2\right)\right].
\end{equation}

With $z=i\omega_n$ and $\sigma=\mathrm{sgn}(\mathrm{Im}\,z)$,
\begin{equation}
    -\left(\omega_n^2+\Gamma|\omega_n|+\epsilon_Z^2\right)=z^2+i\sigma\Gamma z-\epsilon_Z^2\equiv P_\sigma(z)
    =\left(z+\tfrac{i\sigma\Gamma}{2}-\delta_Z\right)\left(z+\tfrac{i\sigma\Gamma}{2}+\delta_Z\right),
\end{equation}
where $\delta_Z\equiv\sqrt{\epsilon_Z^2-\Gamma^2/4}$. The free energy corresponding the Zeeman coupling is therefore
\begin{equation}
    \mathcal A_{z,\mathrm{hyb}}=-\frac T2\sum_{n=-\infty}^{\infty}\ln P_\sigma(i\omega_n)
    =\frac12\oint_{\mathcal C}\frac{dz}{2\pi i}\,n_F(z)\ln P_\sigma(z),
\end{equation}
with $\mathcal C$ encircling the poles of $n_F$ on the imaginary axis counterclockwise. The roots of $P_+$ ($P_-$) lie in the lower (upper) half-plane, so $\ln P_\sigma$, defined as the sum of the logarithms of its two linear factors, is analytic in each half-plane and has a cut only on the real axis. Deforming $\mathcal C$ onto the cut, as in Eqs.~(\ref{eq:app=matsubara-inter-01})--(\ref{eq:Shyb-inter-02}), and using $P_-(x)=P_+(x)^*$ for real $x$,
\begin{equation}
    \mathcal A_{z,\mathrm{hyb}}=-\frac{1}{2\pi}\int_{-D}^{D}dx\,n_F(x)\,\varphi(x)+\mathrm{const.},
\end{equation}
where 
\begin{equation}
    \varphi(x)=\arctan\frac{2(x-\delta_Z)}{\Gamma}+\arctan\frac{2(x+\delta_Z)}{\Gamma}.
\end{equation}
Integrating by parts, using $n_F(x)=\partial_x\left[-T\ln(1+e^{-x/T})\right]$, gives
\begin{equation}
    \mathcal A_{z,\mathrm{hyb}}=-\frac T2\int_{-D}^{D}\frac{dx}{\pi}\ln\left(1+e^{-x/T}\right)\left[\frac{\Gamma/2}{(x-\delta_Z)^2+\Gamma^2/4}+\frac{\Gamma/2}{(x+\delta_Z)^2+\Gamma^2/4}\right]+\mathrm{const.},
\end{equation}
where the constant comes from the boundary term and is temperature independent for $D/T\gg1$, so it drops out of $S=-\partial_T\mathcal A_{z,\mathrm{hyb}}$. Taking $S=-\partial_T\mathcal A_{z,\mathrm{hyb}}$ and rescaling $x\to Tx$, and taking $|D/T|\to\infty$
\begin{equation}
    S_Z=\frac12\int_{-\infty}^\infty\frac{dx}{\pi}\,s(x)\left[\frac{\Gamma/2T}{(x-\delta_Z/T)^2+(\Gamma/2T)^2}+\frac{\Gamma/2T}{(x+\delta_Z/T)^2+(\Gamma/2T)^2}\right],
\end{equation}
where $s(x)=\ln(1+e^{-x})+x/(e^x+1)$ is the single-particle entropy. The bracket depends on $\delta_Z^2=\epsilon_Z^2-\Gamma^2/4$, and the two regimes follow.

For $\epsilon_Z>\Gamma/2$, $\delta_Z$ is real; sending $x\to-x$ in the second term shows the two terms are equal, since the single-particle entropy is even $s(x)=s(-x)$, so
\begin{equation}
    S_Z=S_{z,\mathrm{hyb}}\!\left(\frac{\delta_Z}{T},\frac{\Gamma}{2T}\right).
\end{equation}

For $\epsilon_Z<\Gamma/2$, $\delta_Z$ is imaginary. Using $\frac{\gamma}{(x-E)^2+\gamma^2}=\mathrm{Im}\,\frac{1}{x-E-i\gamma}$ the bracket combines into
\begin{equation}
    \mathrm{Im}\,\frac{2x-i\Gamma}{x^2-i\Gamma x-\epsilon_Z^2}
    =\mathrm{Im}\left[\frac{1}{x-ia}+\frac{1}{x-ib}\right]
    =\frac{a}{x^2+a^2}+\frac{b}{x^2+b^2},
\end{equation}
with $a+b=\Gamma$, $ab=\epsilon_Z^2$, i.e.\ $a,b=\Gamma/2\pm\sqrt{\Gamma^2/4-\epsilon_Z^2}$. Hence
\begin{equation}
    S_Z=\frac12\left[S_{\rm hyb}\!\left(\frac aT\right)+S_{\rm hyb}\!\left(\frac bT\right)\right].
\end{equation}
The remaining Majoranas contribute $\tfrac12S_{\rm hyb}(\Gamma/T)$ per coupled Majorana ($M^\prime-1$ of them) and $\tfrac12\ln2$ per decoupled one ($M-M^\prime-1$ of them), so that, for $M=2N$ and $M^\prime=2N^\prime$,
\begin{equation}
    S_\mathrm{imp}=\left(N^\prime-\tfrac12\right)S_\mathrm{hyb}\!\left(\frac\Gamma T\right)+\left(N-N^\prime-\tfrac12\right)\ln2+S_Z.
\end{equation}
\end{widetext}
\end{document}